\documentclass[10pt,a4paper]{article}

\usepackage[T1]{fontenc}
\usepackage{lmodern}
\usepackage{microtype}
\usepackage[
    backend=biber,
    style=numeric,
    sorting=nyt,
    sortcites=true,
    giveninits=true,
    maxbibnames=6,
    minbibnames=3,
    doi=true,
    eprint=true
]{biblatex}
\usepackage{authblk}

\usepackage{amsmath,amssymb,amsthm,mathtools,mathrsfs}
\usepackage{graphicx}
\usepackage{enumitem}
\usepackage{tikz}
\usetikzlibrary{quantikz2,arrows.meta}
\usetikzlibrary{decorations.pathreplacing}

\usepackage{algorithm}
\usepackage[noend]{algpseudocode}
\algrenewcommand{\algorithmicrequire}{\textbf{Input:}}
\algrenewcommand{\algorithmicensure}{\textbf{Output:}}

\theoremstyle{plain}
\newtheorem{theorem}{Theorem}[section]
\newtheorem{lemma}[theorem]{Lemma}
\newtheorem{proposition}[theorem]{Proposition}
\newtheorem{corollary}[theorem]{Corollary}

\theoremstyle{definition}
\newtheorem{definition}[theorem]{Definition}

\theoremstyle{remark}
\newtheorem{remark}[theorem]{Remark}

\usepackage[colorlinks=true,linkcolor=blue,citecolor=blue,urlcolor=blue]{hyperref}
\usepackage[capitalise,noabbrev,nameinlink]{cleveref}

\newcommand{\RR}{\mathbb{R}}
\newcommand{\CC}{\mathbb{C}}
\newcommand{\NN}{\mathbb{N}}

\newcommand{\bslink}[1]{\ctrl{#1}}
\newcommand{\bsend}{\control{}}

\tikzset{
  pics/delayloop/.style args={#1/#2/#3}{code={
    \node[draw,fill=white,minimum width=7mm,minimum height=5.5mm,
          inner sep=0pt,font=\small] at (0,0) {$B_{#1}$};
    \coordinate (-in)  at (-0.35,-0.14);
    \coordinate (-out) at ( 0.35,-0.14);
    \draw[-{Latex[length=1.6mm]},rounded corners=5pt]
      (0.35,0.14) -- (0.78,0.14) -- (0.78,#3)
      -- (-0.78,#3) -- (-0.78,0.14) -- (-0.35,0.14);
    \node at (0,{#3-0.30}) {$\ell_{#1}=#2$};
  }}
}

\title{Characterization and Compilation of Optical\\
Loop-Based Time-Bin Interferometers%
    \thanks{This work is supported by the ReNewQuantum ERC Synergy grant agreement No. 810573, CLUSTEC from the Horizon Europe program No. 101080173, Innovation Fund Denmark through the Grand Solutions project TopQC2X (Topological Photonic Quantum Computing and its Applications) grant no.~3200-00030B, and the Simons Foundation collaboration grant on New Structures in Low-Dimensional Topology. The first named author is supported by A PhD-stipend, which the second named author was awarded via the DeiC PhD Scholarship program on Quantum Algorithms or Quantum Software.}
}

\author[1]{Frederik Rosendal Rytter}
\author[1,2]{J{\o}rgen Ellegaard Andersen}

\affil[1]{Center for Quantum Mathematics, University of Southern Denmark}
\affil[2]{Danish Institute for Advanced Study, University of Southern Denmark}

\date{\today}

\begin{document}

\maketitle

\begin{abstract}
Using Gaussian boson sampling to solve computational problems requires encoding problem instances in input states and interferometer settings.  For loop-based time-bin interferometers we study which unitary transformations can be implemented to better understand the restrictions imposed by the optical architecture. For divisible sequential composites, in which each loop length divides the next, we establish necessary and sufficient conditions for a target unitary to be implementable up to independent output phases. The conditions consist of vanishing entries and rank bounds on submatrices. They can be expressed as polynomial equations in the real and imaginary part of the matrix entries, identifying the implementable set as a real algebraic subset of $U(m)$. For strictly increasing loop lengths, we determine its real dimension, obtain the uniform bound $O(m\log m)$, and prove that the set is nowhere dense and has Haar measure zero in $U(m)$ for $m \geq 4$. Furthermore, we develop a compilation algorithm that decides implementability in exact arithmetic and, when the target is implementable, returns beamsplitter parameters that realizes it. For strictly increasing loop lengths, the algorithm can be implemented using $O(m^3)$ arithmetic operations and $O(m^2)$ memory. The results concern passive linear interferometers and are independent of the optical input state.
\end{abstract}

\section{Introduction}

Gaussian boson sampling (GBS) is a special-purpose photonic quantum computing model in which squeezed states of light pass through a passive linear-optical interferometer and are measured using photon-number-resolving detectors \cite{Hamilton2017}. Building on the boson sampling (BS) proposal of Aaronson and Arkhipov \cite{Aaronson2013}, GBS has attracted interest as a platform for demonstrating quantum advantage, supported by conditional hardness results for approximate classical sampling from ideal GBS distributions \cite{Grier2022}. Beyond sampling itself, proposed applications of GBS include approximating certain Gaussian-weighted integrals \cite{Andersen2025first,Andersen2025second}. Such applications require encoding problem instances into the input states and interferometer settings. Understanding which transformations a given optical architecture can implement therefore helps identify which problem instances are compatible with that architecture.

Several large-scale GBS experiments have reported quantum advantage \cite{Zhong2020,Madsen2022,Liu2026}. Programmable integrated interferometers have also been used to demonstrate GBS on an eight-mode Xanadu device \cite{Arrazola2021} and single-photon boson sampling on Quandela's Ascella processor \cite{Maring2024} and on a QuiX processor \cite{CorreaAnguita2025, Taballione2021}. Of particular interest to us are experiments in which optical loops couple different time bins. Loop-based time-bin interferometers form the basis of ORCA Computing's PT Series of photonic quantum processors \cite{ORCAPTSeries}. Experiments on these processors include applications to combinatorial optimization \cite{Makarovskiy2025,Park2026} and generative modelling \cite{Bacarreza2026}. On Xanadu's Borealis processor, three sequential optical loops with delays of $1$, $6$, and $36$ time bins enabled GBS experiments on $216$ modes \cite{Madsen2022}. Alongside these experiments, classical tensor-network methods have exploited photon loss to approximately sample from models of experimental GBS devices \cite{Oh2024}. These developments motivate a closer study of the optical interferometers used in these sampling experiments and the restrictions that their circuit topologies impose on the implementable transformations.

Motes et al.\ \cite{Motes2014} proposed a scalable loop-based architecture for boson sampling using time-bin encoding. The optical input is encoded in temporal modes of a single spatial channel, and dynamically controlled beamsplitters and optical delay loops allow different time bins to interfere. Reusing the same beamsplitter at successive time steps allows many two-mode interactions to be implemented with few physical components \cite{Sund2024}. Optical loops of possibly different lengths can be connected in sequence to form a \textit{sequential composite}, in which each loop implements a prescribed sequence of two-mode interactions. Related loop-based architectures have been proposed for high-dimensional GBS \cite{Deshpande2022}, and Nov{\'a}k et al.\ \cite{Novak2025} investigated the classical simulability of sequential composites, including three-loop power-law composites with loop lengths $(1, q, q^2)$. This paper concerns the more general family of \textit{divisible sequential composites}, in which each loop length divides the next. 

The mathematical problem of interest is to determine which unitary transformations an optical circuit with a fixed topology can realize, and how to find parameters implementing a given target transformation. 
For universal interferometers, the triangular and rectangular designs by Reck et al.\ \cite{Reck1994} and Clements et al.\ \cite{Clements2016}, respectively, provide methods for unitary synthesis. Programmable universal interferometers have been realized using integrated photonics, including the $12$-mode processor of Taballione et al.\ \cite{Taballione2021} and the $24$-mode interferometer of Quandela's Belenos processor \cite{Karooby2026}. For restricted interferometers, the existence of an implementation is itself part of the problem. Goubault de Brugi{\`e}re et al.\ \cite{GoubaultdeBrugiere2026} developed a compiler based on the Bruhat decomposition that determines whether a target unitary is implementable on a given linear nearest-neighbour interferometer and, if so, computes the required optical settings. Here, we address these questions for divisible sequential composites.

Our main result, \cref{theorem:characterization}, gives necessary and sufficient conditions for a target unitary to be implementable on a given divisible sequential composite on $m$ modes. Implementability is understood up to independent output phases on all modes, which do not affect photon-number statistics. The conditions are expressed through vanishing entries and rank bounds on submatrices of the target. These conditions can be reformulated as polynomial equations in the real and imaginary parts of the matrix entries, identifying the set of implementable unitaries as a real algebraic subset of $U(m)$. The proof constructs a factorization of every implementable target into the prescribed optical loops, up to output phases.

We also investigate the geometric consequences of this characterization. For strictly increasing loop lengths, we determine the real dimension of the set of implementable unitaries and show that it is $O(m\log m)$, which is asymptotically negligible compared with the dimension $m^2$ of $U(m)$. Under the same assumption, for $m\geq4$, the set of implementable interferometers is nowhere dense and has Haar measure zero in $U(m)$. These architectures therefore cannot approximate every target in $U(m)$ to arbitrary precision. These geometric restrictions do not, by themselves, determine the classical complexity of sampling from the output photon statistics for a given input state.

Finally, we formulate the construction in the proof of \cref{theorem:characterization} as an explicit compilation algorithm. Given the loop lengths and a target unitary, the algorithm determines in exact arithmetic whether the target is implementable and, if so, returns the beamsplitter parameters that realize it up to output phases. Correctness holds for any choice of divisible loop lengths. For strictly increasing loop lengths, the algorithm can be implemented using $O(m^3)$ arithmetic operations and $O(m^2)$ memory. Although GBS motivates the study of these architectures, the characterization and compilation results concern passive linear interferometers and apply to any optical input state.

The paper is structured as follows. \cref{section:background} introduces linear-optical circuits and GBS, explains how GBS samples can be used to approximate Gaussian expectation problems, and defines implementability, compilation, and loop-based time-bin interferometers. \cref{section:results} presents the main results; characterization of implementable interferometers, its geometric consequences, and a compilation algorithm. The proofs of the characterization and geometric results are given in \cref{section:characterization} and \cref{section:geometric}. In \cref{section:compilation}, we describe the compilation algorithm and establish its correctness and complexity bounds. We conclude with a discussion of the results and directions for future work in \cref{section:conclusion}.

\section{Background} \label{section:background}

We first describe how the components of a linear-optical circuit determine its unitary matrix. We then introduce GBS and explain how its samples can be used to approximate Gaussian expectation problems. The optical encodings required by these applications motivate the notions of implementability and compilation for a fixed circuit topology. Finally, we introduce the loop-based time-bin interferometers studied in this paper.

\subsection{Linear Optical Circuits} \label{subsec:optics}

A lossless passive linear-optical interferometer on $m$ modes is represented by a unitary operator $\hat{\mathcal{U}}$ on the $m$-mode bosonic Fock space. Its action on the creation operators is given by
\begin{equation*} 
    \hat{\mathcal{U}}\hat{a}_i^\dagger\hat{\mathcal{U}}^\dagger = \sum_{j = 1}^m U_{ji}\hat{a}_j^\dagger.
\end{equation*}
The matrix $U$ with entries $U_{ij}$ is unitary as a consequence of the bosonic commutation relations. With the standard convention $\hat{\mathcal{U}}\ket{0}=\ket{0}$, the matrix $U$ uniquely determines $\hat{\mathcal{U}}$. We call $U$ the \emph{interferometer matrix} and interpret its entry $U_{ji}$ as the single-photon transition amplitude from input mode $i$ to output mode $j$.

Any interferometer matrix $U\in U(m)$ can be realized by a suitable arrangement of beamsplitters and phase shifters \cite{Reck1994,Clements2016}. The balanced beamsplitter $S$ and the single-mode phase shifter $P(\alpha)$ have mode matrices given by
\begin{equation*}
    S \coloneqq \frac{1}{\sqrt{2}} \begin{bmatrix}
        1 & i\\
        i & 1
    \end{bmatrix}, \qquad
    P(\alpha) \coloneqq [e^{i\alpha}].
\end{equation*}
On $m$ modes, we write $P_i(\alpha) \coloneqq I_{i-1} \oplus P(\alpha) \oplus I_{m-i}$ for a phase shift on mode $i$, where $I_k$ denotes the $k \times k$ identity matrix. These components can be combined into the phase-augmented beamsplitter, with mode matrix given by
\begin{equation*}
    B(\theta,\phi) \coloneqq \begin{bmatrix}
        \cos\theta & -e^{-i\phi}\sin\theta\\
        e^{i\phi}\sin\theta & \cos\theta
    \end{bmatrix}
    = e^{-i\theta}P_1(-\phi)\,S^*P_1(2\theta)S\,P_1(\phi).
\end{equation*}
This is the beamsplitter convention used in the Strawberry Fields Python library \cite{Killoran2019},  with transmission and reflection amplitudes $t=\cos\theta$ and $r=e^{i\phi}\sin\theta$, respectively. Throughout, we refer to $B(\theta,\phi)$ simply as a beamsplitter.

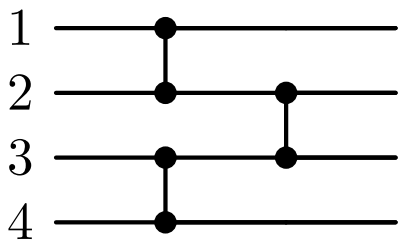
\begin{figure}[!htbp]
    \centering
    \begin{quantikz}[row sep=0.28cm, column sep=0.65cm]
        \lstick{$1$} & \ctrl{1}   & \qw        & \qw \\
        \lstick{$2$} & \control{} & \ctrl{1}   & \qw \\
        \lstick{$3$} & \ctrl{1}   & \control{} & \qw \\
        \lstick{$4$} & \control{} & \qw        & \qw
    \end{quantikz}
    \caption{A four-mode interferometer. The beamsplitters on
    $(1,2)$ and $(3,4)$ act in parallel, followed by a beamsplitter
    on $(2,3)$. The interferometer matrix is $U=B_{23}B_{34}B_{12}$,
    with the beamsplitter parameters suppressed.}
    \label{fig:optical_circuit_example}
\end{figure}

In our circuit diagrams, each horizontal wire represents an optical mode, and a pair of dots joined by a vertical line represents a beamsplitter acting on the two marked modes. We write $B_{ij}(\theta,\phi)$ for the matrix that acts as $B(\theta,\phi)$ on the ordered pair of modes $(i,j)$ and as the identity on the remaining modes. We read circuits from left to right, so later operations appear on the left in the matrix product. For components acting in parallel on disjoint sets of modes, the mode matrices combine by direct sum when the modes are grouped accordingly. This is different from the corresponding operators on the Fock spaces, which combine by tensor product. For an example of an optical circuit, see \cref{fig:optical_circuit_example}.

We describe the \emph{circuit topology} of an $m$-mode circuit of $L$ beamsplitters by an ordered list of interacting mode pairs $\mathcal{T} \coloneqq ((i_1,j_1),\ldots,(i_L,j_L))$. For a fixed topology, the parameters $\vartheta=(\theta_1,\phi_1,\ldots,\theta_L,\phi_L) \in[0,2\pi)^{2L}$ determine the interferometer matrix as follows
\begin{equation*} 
    V_{\mathcal{T}}(\vartheta) \coloneqq B_{i_L j_L}(\theta_L,\phi_L)\cdots B_{i_1 j_1}(\theta_1,\phi_1).
\end{equation*}
Two consecutive beamsplitters on disjoint mode pairs commute and may therefore be listed in either order, with their settings carried along. For instance, either $(1,2)$ or $(3,4)$ may be listed first in \cref{fig:optical_circuit_example}.

\subsection{Gaussian Boson Sampling} \label{subsection:GBS}

Different choices of input states and output measurements lead to different optical sampling models. In boson sampling (BS), the input is a product of single-photon and vacuum states, and the output is measured in the photon-number basis \cite{Aaronson2013}. In Gaussian boson sampling (GBS), the input is instead a product of single-mode squeezed vacuum states \cite{Hamilton2017}. We now describe the pure, lossless GBS model with no displacement and photon-number-resolving detection.

Let $r_1,\ldots,r_m\geq0$ be the squeezing parameters of the input state and $U\in U(m)$ the interferometer matrix. These settings determine the complex symmetric \textit{sampling matrix}
\begin{equation} \label{eq:gbs_ matrix}
    A = U\Sigma U^T,
    \qquad
    \Sigma \coloneqq
    \operatorname{diag}(\tanh r_1,\ldots,\tanh r_m).
\end{equation}
Photon-number detectors return photon patterns $I=(i_1,\ldots,i_m)\in\NN_0^m$, where $i_j$ is the number of photons detected in output mode $j$. Its total photon number is $|I|\coloneqq\sum_{j=1}^m i_j$. The \emph{GBS sampling distribution} is given by
\cite{Hamilton2017,Andersen2025first}
\begin{equation} \label{eq:gbs_distribution} 
    P(I) \coloneqq
    \frac{d}{I!}\left|\operatorname{Haf}(A_I)\right|^2,
    \qquad
    I! \coloneqq \prod_{j=1}^m i_j!.
\end{equation}
The normalization factor is
\begin{equation*}
    d \coloneqq
    \sqrt{\det(I_m-AA^*)}
    =
    \prod_{j=1}^m\sqrt{1-s_j^2}
    =
    \prod_{j=1}^m\frac{1}{\cosh r_j},
\end{equation*}
where $s_j=\tanh r_j$ are the singular values of $A$. Thus, $d$ depends only on the input squeezing parameters. The matrix $A_I$ is obtained by repeating row and column $j$ of $A$ exactly $i_j$ times. For a symmetric matrix $M\in\CC^{2k\times2k}$, the hafnian is defined by
\begin{equation*}
    \operatorname{Haf}(M)
    \coloneqq
    \frac{1}{2^k k!}
    \sum_{\sigma\in S_{2k}}
    \prod_{j=1}^k
    M_{\sigma(2j-1),\sigma(2j)},
\end{equation*}
where $S_{2k}$ is the symmetric group on $2k$ elements. We define the hafnian of the empty matrix to be one and that of a square matrix of odd order to be zero. Consequently, $P(I)=0$ whenever $|I|$ is odd. Exact computation of hafnians is worst-case $\#\mathrm{P}$-hard \cite{Hamilton2017}. Conditional hardness results also hold for approximate classical sampling from suitable families of ideal GBS distributions \cite{Grier2022}. 

Photon-number measurements are insensitive to output phases. This motivates an equivalence relation on interferometer matrices. Indeed, for a diagonal unitary $D=\operatorname{diag}(e^{i\alpha_1},\ldots,e^{i\alpha_m})$, the corresponding Fock-space operator acts on number states as
\begin{equation*}
    \widehat{D}\ket{i_1,\ldots,i_m}
    =
    e^{i\sum_{k=1}^m i_k\alpha_k}
    \ket{i_1,\ldots,i_m}.
\end{equation*}
Thus, the interferometer matrices $W$ and $DW$ produce the same photon-number statistics for every input state. Writing $T^m$ for the group of diagonal unitaries in $U(m)$, we call two interferometers \emph{equivalent up to output
phases} if
\begin{equation*}
    U\sim W
    \quad\Longleftrightarrow\quad
    U=DW \text{ for some } D\in T^m.
\end{equation*}
This equivalence will be used throughout the paper.

Conversely, every complex symmetric matrix $A$ with singular values $s_1, \dots, s_m$ strictly less than one admits a Takagi decomposition \cite{Houde2024}
\begin{equation*}
    A = U\mathrm{diag}(s_1, \dots, s_m)U^T, \quad U \in U(m).
\end{equation*}
The unitary factor $U$ need not be unique. If the input squeezing parameters can be chosen independently and $|| A ||_{\text{op}} < 1$, we can set $r_j = \mathrm{arctanh}(s_j)$. To realize the encoding, it remains to implement an optical interferometer with matrix $U$ up to output phases. Encoding problem data in $A$ therefore translates into requirements on the input squeezing and interferometer settings.

\subsection{Gaussian Expectation Problems} \label{subsection:GEPs}

The hafnians appearing in the GBS sampling distribution also describe moments of Gaussian random variables. This connection underlies the methods of Jørgen Ellegaard Andersen and Shan Shan \cite{Andersen2025first,Andersen2025second} for approximating Gaussian expectation problems (GEPs). Specifically, we consider
\begin{equation*}
    \mu_{\mathrm{Haf}}
    \coloneqq
    \int_{\RR^m} f(x)g(x)\,\mathrm{d}x,
\end{equation*}
where
\begin{equation*}
    f(x) \coloneqq \sum_{k=0}^K \sum_{|I| = k} a_I x^I,
    \qquad
    a_I\in\RR,
    \qquad
    x^I \coloneqq \prod_{j=1}^m x_j^{i_j},
\end{equation*}
and
\begin{equation*}
    g(x) \coloneqq (2\pi)^{-m/2}(\det(B))^{-1/2} \exp\left(-\frac{1}{2}x^TB^{-1}x\right).
\end{equation*}
Here, $g$ is the Gaussian probability density with zero mean and real symmetric positive-definite covariance matrix $B$. For $K<\infty$, the function $f$ is a multivariate polynomial. We also allow $K=\infty$, provided that
\begin{equation*}
    \int_{\RR^m}
    \sum_{k=0}^K \sum_{|I| = k}|a_Ix^I|\,g(x)\,\mathrm{d}x
    <\infty.
\end{equation*}
This condition allows us to interchange integration and summation by Fubini's theorem. Wick's theorem then gives
\begin{equation*}
    \mu_{\mathrm{Haf}} = \sum_{k=0}^{\lfloor K/2 \rfloor} \sum_{|I| = 2k} a_I\mathrm{Haf}(B_I),
\end{equation*}
since Gaussian moments of odd total degree vanish. This rewrites the problem into a weighted sum of hafnians, directly connecting it to GBS.

Assume for simplicity that the eigenvalues of $B$ are strictly less than one, so that $B$ itself is a valid GBS sampling matrix. By \cref{subsection:GBS}, the corresponding
distribution is
\begin{equation*}
    P_B(I)
    =
    \frac{d}{I!}|\mathrm{Haf}(B_I)|^2,
    \qquad
    d=\sqrt{\det(I_m-BB^*)}.
\end{equation*}
Thus, the probabilities are proportional to the squared magnitudes of the Gaussian moments appearing in $\mu_{\mathrm{Haf}}$. Following \cite{Andersen2025second}, suppose that the signs $\sigma_I\coloneqq\operatorname{sgn}(\operatorname{Haf}(B_I))$ can be computed efficiently. No sign information is needed when $B$ has positive entries, since all terms $\mathrm{Haf}(B_I)$ are then positive. 

Let $S_n^{(I)}$ denote the number of occurrences of pattern $I$ among $n$ independent and identically distributed GBS samples. Replacing $P_B(I)$ by its empirical estimate $S_n^{(I)}/n$ gives the probability estimator
\begin{equation*}
    \mathcal{E}_n^{\mathrm{GBS-P}}
    \coloneqq
    \sum_{k=0}^{\lfloor K/2 \rfloor} \sum_{|I| = 2k}
    a_I\sigma_I
    \sqrt{\frac{I!}{d}} \sqrt{\frac{S_n^{(I)}}{n}}.
\end{equation*}
Under the additional assumptions on $B$ and the coefficients $a_I$ in \cite{Andersen2025first}, the authors derive sufficient sample-size bounds ensuring that, for
$0<\epsilon,\delta<1$ and $\mu_{\mathrm{Haf}}\neq0$,
\begin{equation*}
    \mathbb{P}\left(
        \left|\mathcal{E}_n^{\mathrm{GBS-P}}
              -\mu_{\mathrm{Haf}}\right|
        >\epsilon|\mu_{\mathrm{Haf}}|
    \right)
    <\delta.
\end{equation*}
Thus, for sample sizes satisfying these bounds, the estimator achieves relative error at most $\epsilon$ with probability at least $1-\delta$. Within their specified problem space, they identify nonempty open subsets for which the derived sufficient sample-size bounds for GBS-P are exponentially smaller than the corresponding bounds for plain Monte Carlo integration, at the same relative-error tolerance and success probability \cite{Andersen2025first}.

For a special class of Gaussian expectation problems whose
moment expansions involve squared hafnians, the authors
develop an estimator based on importance sampling, denoted by GBS-I.
This estimator does not require computation of signs of hafnians. They prove similar advantage results for this estimator compared to plain Monte Carlo integration 
\cite{Andersen2025first,Andersen2025second}.

In this application, the covariance matrix $B$ determines the GBS sampling distribution, while the coefficients $a_I$ enter the classical post-processing of the samples. As described in \cref{subsection:GBS}, a Takagi factorization $B=U\Sigma U^T$ translates this matrix into input squeezing parameters and an interferometer matrix $U$. Implementing $U$ up to output phases is sufficient to obtain the required distribution. Whether such an interferometer matrix can be implemented on a fixed circuit topology, and how to find the corresponding optical settings, are the implementability and compilation questions considered next.

\subsection{Implementability and Compilation} \label{subsec:implementability_and_compilation}

We now formulate implementability and compilation for a fixed circuit topology. In programmable integrated photonics \cite{Taballione2021}, for example, the sequence of interacting mode pairs is fixed, while the beamsplitter settings can be varied. We first define which interferometers can be implemented by varying these settings.

\begin{definition}[Implementability]
    Let $\mathcal{T}$ be an $m$-mode circuit topology with $L$ beamsplitters. A target unitary $U\in U(m)$ is \emph{implementable up to output phases} on $\mathcal{T}$ if there exist parameters $\vartheta\in[0,2\pi)^{2L}$ such that
    \begin{equation*}
        U \sim V_{\mathcal{T}}(\vartheta).
    \end{equation*}
    We denote the set of such targets by $\mathcal{R}_{\mathcal{T}}$. We call $\mathcal{T}$ \emph{universal} if $\mathcal{R}_{\mathcal{T}}=U(m)$ and \emph{restricted} otherwise.
\end{definition}
\begin{remark}
    Universality here refers to the finite-dimensional group $U(m)$ of interferometer matrices, with output phases disregarded. We assume that the beamsplitter parameters can be tuned independently over their full ranges. Under these assumptions, the triangular mesh of Reck et al. \cite{Reck1994} and the rectangular mesh of Clements et al. \cite{Clements2016} are both universal.
\end{remark}

Implementability asks whether suitable beamsplitter parameters exist. Given an implementable target, \emph{compilation} is the task of finding such parameters. In gate-based quantum computing, compilation involve choosing a sequence of gates from a native gate set. In the optical circuits considered here, the sequence of mode pairs is fixed, and the compiler determines the parameters of the corresponding beamsplitters.

As an example, on the universal rectangular circuit topology by Clements et al. \cite{Clements2016}, compilation can be done using a QR-decomposition scheme. For circuit topologies with linear nearest-neighbor
connectivity, consisting of Mach-Zender interferometers instead of beamsplitters, Goubault de Brugi\`ere et al. \cite{GoubaultdeBrugiere2026} use the Bruhat decomposition on the general linear group to decide implementability and recover parameters for each implementable target. 

We have described circuit topologies using beamsplitters. An alternative is to use Mach-Zehnder interferometers (MZIs) as the elementary two-mode blocks, as in \cite{GoubaultdeBrugiere2026}. With $S$ denoting the balanced beamsplitter and $P_1$ a phase shift on the first mode, we use the convention
\begin{equation*}
    M(\alpha,\beta) \coloneqq S P_1(\alpha) S P_1(\beta),
\end{equation*}
where $\alpha$ is the internal phase and $\beta$ the external phase. It follows from standard commutation relations between beamsplitters and phase shifters, that for a fixed circuit topology, these two choices result in the same set of implementable unitaries. We may therefore without loss of generality use beamsplitters throughout our study of characterization and compilation for loop-based time-bin interferometers.

\begin{proposition}[Choice of two-mode component] \label{prop:gate_choice}
    Fix an ordered topology $\mathcal T$ of two-mode blocks.
    Assume that the blocks are ideal and independently tunable
    over their full parameter ranges. Then the set of targets
    implementable on $\mathcal T$ up to output phases is the
    same for beamsplitters, MZIs, and arbitrary
    $U(2)$ blocks.
\end{proposition}
\begin{proof}
    The proof follows from three quick observations. Firstly, any $U \in U(2)$ can be written as follows
    \begin{equation*}
        U = e^{i\gamma}\begin{bmatrix}
            e^{i\alpha}\cos\theta & -e^{-i\beta}\sin\theta \\
            e^{i\beta}\sin\theta & e^{-i\alpha}\cos\theta
        \end{bmatrix} = \begin{bmatrix}
            e^{i(\gamma+\alpha)} & 0 \\
            0 & e^{i(\gamma-\alpha)}
        \end{bmatrix} B(\theta, \alpha+\beta)
    \end{equation*}
    and is therefore equivalent to a beamsplitter, $U \sim B(\theta, \alpha+\beta)$. Secondly, any MZI can be written as follows
    \begin{equation*}
        \mathrm{MZI}(\alpha, \beta) = ie^{i\alpha/2} \begin{bmatrix}
        e^{i\beta} & 0 \\
        0 & -1 
    \end{bmatrix} B\left( \frac{\pi-\alpha}{2}, \beta+\pi \right)
    \end{equation*}
    and is therefore also equivalent to a beamsplitter. Both equations are easy to check by direct matrix multiplication. It is therefore clear that, for any beamsplitter parameters $\theta, \phi \in [0, 2\pi)$, we can find $U \in U(2)$ and parameters $\alpha, \beta \in [0, 2\pi)$ such that
    \begin{equation*}
        B(\theta, \phi) \sim U \quad \mathrm{and} \quad B(\theta, \phi) \sim \mathrm{MZI}(\alpha, \beta).
    \end{equation*}
    In words, arbitrary $U(2)$ blocks and MZIs can implement any beamsplitter up to equivalence. Now replace each block in the fixed topology using the equations above. This introduces phases prior to each beamsplitter. These can be moved all the way to the right in the circuit, equivalently to left in the matrix product, due to the commutation relation below
    \begin{equation*}
        B(\theta, \phi)D = DB(\theta, \phi + \alpha_1 - \alpha_2), \quad D = \mathrm{diag}(e^{i\alpha_1}, e^{i\alpha_2}) \in T^2.
    \end{equation*}
    In doing so, the phases of the individual beamsplitters is changed, but importantly, they are still beamsplitters. The resulting circuit is therefore equivalent to a circuit with same ordered topology, but with two-mode blocks being beamsplitters. Therefore, up to equivalence, the set of implementable interferometers for the fixed ordered topology using arbitrary $U(2)$ blocks, MZIs, or beamsplitters coincide.
\end{proof}

\subsection{Loop-Based Time-Bin Interferometers} \label{subsec:loops}

Motes et al. \cite{Motes2014} proposed a loop-based architecture for boson sampling using time-bin encoding. The optical input is encoded in $m$ temporal modes of a single spatial channel. Dynamically controlled beamsplitters and optical delay loops allow different time bins to interfere. Reusing the same beamsplitter at successive time steps allows many two-mode interactions to be implemented with few physical components \cite{Sund2024}. Although the original proposal considers single-photon and vacuum inputs, the interferometer acts on arbitrary states of the $m$ modes. We first describe the ideal, lossless operation of a single loop.

\begin{figure}[!htbp]
    \centering
    \begin{tikzpicture}[
      x=1cm,
      y=1cm,
      line width=0.5pt,
      font=\small
    ]
        \pic (Lone) at (4.80,0.14) {delayloop={1/1/1.05}};
        \pic (Ltwo) at (7.40,0.14) {delayloop={2/2/1.70}};
        
        \draw[-{Latex[length=1.6mm]}]
        (0,0) -- (Lone-in);
        
        \draw[-{Latex[length=1.6mm]}]
        (Lone-out) -- (Ltwo-in);
        
        \draw[-{Latex[length=1.6mm]}]
        (Ltwo-out) -- (12.0,0);
        
        \foreach \j in {1,...,6} {
        \node[anchor=south,font=\footnotesize]
          at ({3.45-0.59*(\j-1)},0.10)
          {$\lvert \psi_{\j}\rangle$};
        }

        \foreach \j in {1,...,6} {
          \node[anchor=south] at ({11.1-0.43*(\j-1)},0.10)
            {$\j'$};
        }
        
        \node[anchor=north] at (1.98,-0.22)
        {input time bins};
        
        \node[anchor=north] at (10.0,-0.22)
        {output time bins};
    \end{tikzpicture}
    
    \par\vspace{3mm}
    
    %
    %
    \begin{quantikz}[
      row sep={0.48cm,between origins},
      column sep={0.82cm,between origins},
      thin lines
    ] 
        \lstick{$\lvert \psi_1\rangle$}
         & \bslink{1}
           \gategroup[
             wires=6,
             steps=5,
             style={
               dashed,draw=black!45,
               inner xsep=5pt,inner ysep=6pt
             },
             label style={
               label position=above,
               anchor=south,yshift=2pt
             }
           ]{$\ell_1=1$}
         & \qw & \qw & \qw & \qw & \qw
         & \bslink{2}
           \gategroup[
             wires=6,
             steps=4,
             style={
               dashed,draw=black!45,
               inner xsep=5pt,inner ysep=6pt
             },
             label style={
               label position=above,
               anchor=south,yshift=2pt
             }
           ]{$\ell_2=2$}
         & \qw & \qw & \qw & \rstick{$1'$}
        \\
        \lstick{$\lvert \psi_2\rangle$}
         & \bsend & \bslink{1} & \qw & \qw & \qw & \qw
         & \qw & \bslink{2} & \qw & \qw
         & \rstick{$2'$}
        \\
        \lstick{$\lvert \psi_3\rangle$}
         & \qw & \bsend & \bslink{1} & \qw & \qw & \qw
         & \bsend & \qw & \bslink{2} & \qw 
         & \rstick{$3'$}
        \\
        \lstick{$\lvert \psi_4\rangle$}
         & \qw & \qw & \bsend & \bslink{1} & \qw & \qw
         & \qw & \bsend & \qw & \bslink{2} 
         & \rstick{$4'$}
        \\
        \lstick{$\lvert \psi_5\rangle$}
         & \qw & \qw & \qw & \bsend & \bslink{1} & \qw
         & \qw & \qw & \bsend & \qw
         & \rstick{$5'$}
        \\
        \lstick{$\lvert \psi_6\rangle$}
         & \qw & \qw & \qw & \qw & \bsend & \qw
         & \qw & \qw & \qw & \bsend
         & \rstick{$6'$}
    \end{quantikz}
    
    \caption{Two sequential optical loops of lengths $\ell_1=1$ and $\ell_2=2$ acting on six time-bin modes (top), and the corresponding unfolded circuit (bottom). Each connected pair of dots represents one interaction at the programmable beamsplitter of the corresponding loop. The input kets illustrate a product of six single-mode states, and the primed indices label the output modes. Deterministic loading and unloading are implicit, and auxiliary vacuum modes are omitted.}
    \label{fig:two-loop-interferometer}
\end{figure}
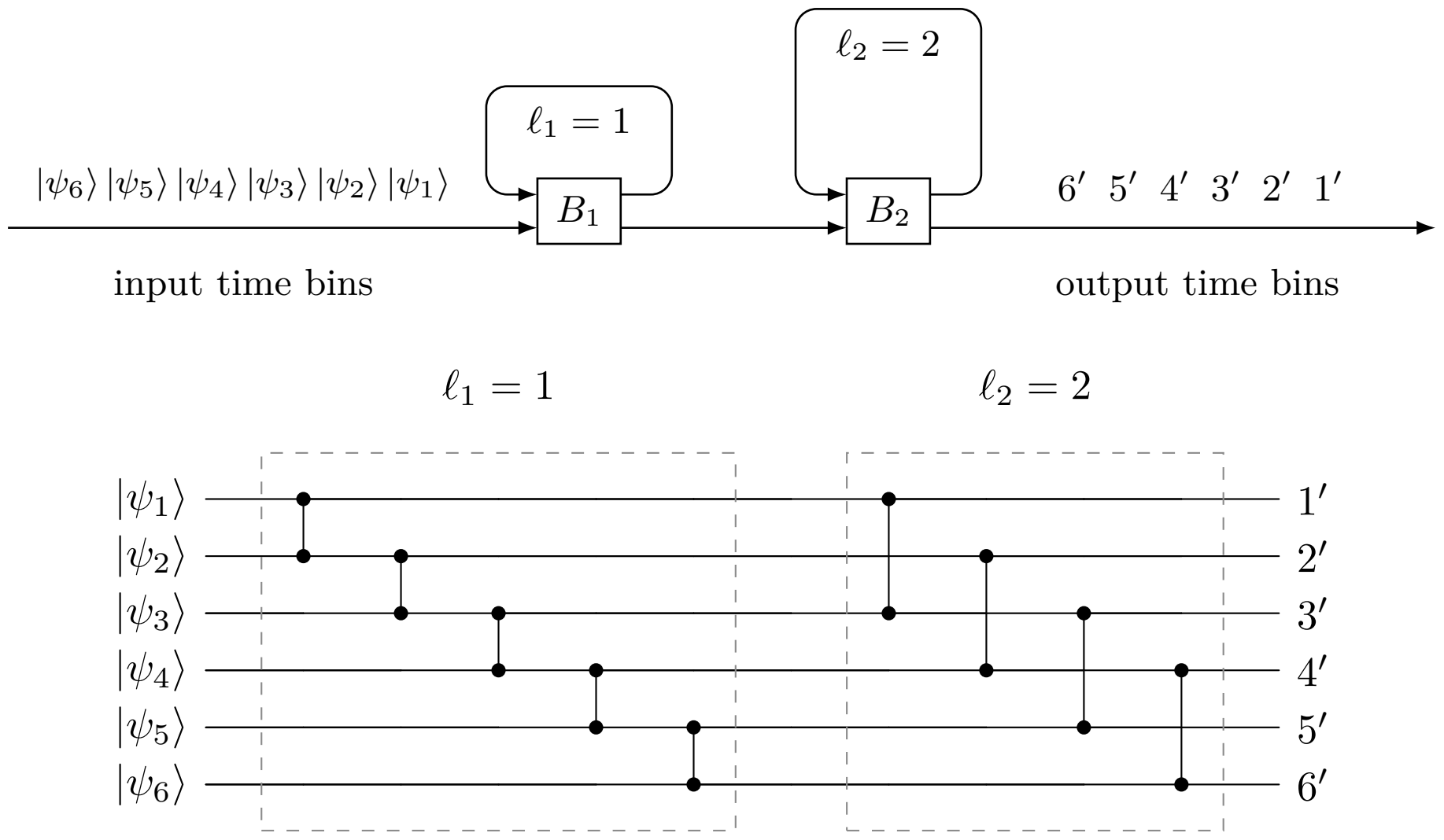

The input consists of $m$ temporal modes separated by a time interval $\tau$. An optical loop of length $\ell$ consists of a programmable beamsplitter with one output connected to one input through a delay line with round-trip time $\ell\tau$. The remaining two ports function as an external input and output, as shown in \cref{fig:two-loop-interferometer}. We assume perfect mode matching and independent control of the beamsplitter parameters at each interaction.

For a loop of length $1 \leq \ell < m$, we use the loading and unloading convention of Motes et al. \cite{Motes2014}, extended to arbitrary loop lengths as in \cite{Novak2025}. The loop is initially in the vacuum state, and the beamsplitter deterministically loads the first $\ell$ input bins into the loop, by making it fully reflective. Each subsequent input meets the returning field at the beamsplitter, with one output leaving the device and the other recirculating. After the final input arrives, the beamsplitter deterministically unloads the remaining circulating field to the output, again by making it fully reflective. Unfolding the $m-\ell$ programmable beamsplitters gives the following circuit topology, illustrated in \cref{fig:two-loop-interferometer}.

\begin{definition}[Optical loop] \label{def:optical_loop}
    An $m$ mode optical loop of length $\ell$, where $1 \leq \ell < m$, is an optical circuit with circuit topology given by
    \begin{equation*}
        \mathcal{T}_\ell := ((1, 1+\ell), (2, 2+\ell), \dots, (m-\ell, m)).
    \end{equation*}
    We denote its interferometer matrix by $V_\ell(\vartheta) := V_{\mathcal{T}_\ell}(\vartheta)$ and the beamsplitter parameters by $\vartheta = (\theta_1, \phi_1, \dots, \theta_{m-\ell}, \phi_{m-\ell})$.
\end{definition}

Boson sampling on a single optical loop can be simulated efficiently using tensor network methods. Indeed, a loop of length $\ell$ decomposes into $\ell$ independent chains, one for each residue class modulo $\ell$, to which the single-loop simulation of Lubasch et al. \cite{Lubash2018} applies. By composing optical loops in sequence, we obtain more complex interferometers, as illustrated in \cref{fig:two-loop-interferometer}.

Novák et al.~\cite{Novak2025} studied, in particular, three-loop power-law composites with loop lengths $(1,q,q^2)$. For alternating single-photon and vacuum inputs, their heuristic estimates indicate that the memory required by their progressive simulator are outside the chosen supercomputer memory budget for $q>5$, motivating further study of loop-based time-bin interferometers. Here we consider the more general family in which each loop length divides the next, and ask which interferometers can be implemented on such a circuit topology.

\begin{definition}[Sequential and divisible composites] \label{def:sequential_composite}
    Let $\boldsymbol{\ell}=(\ell_1,\ldots,\ell_\Lambda)$ be an ordered tuple of loop lengths with $1\leq \ell_r<m$ for each $r$. The \emph{sequential composite} with loop lengths $\boldsymbol{\ell}$ is the $m$-mode optical circuit whose topology $\mathcal{T}_{\boldsymbol{\ell}}$ is obtained by concatenating the circuit topologies $\mathcal{T}_{\ell_1},\ldots,\mathcal{T}_{\ell_\Lambda}$ in that order. Its interferometer matrix is given by
    \begin{equation*}
        V_{\boldsymbol{\ell}}(\vartheta) := V_{\ell_\Lambda}(\vartheta_\Lambda) \cdots V_{\ell_1}(\vartheta_1),
    \end{equation*}
    with beamsplitter parameters
    \begin{equation*}
        \vartheta=(\vartheta_1,\ldots,\vartheta_\Lambda) \in \Theta_{\boldsymbol{\ell}} := \prod_{r=1}^{\Lambda}[0,2\pi)^{2(m-\ell_r)}.
    \end{equation*}
    We denote the set of unitaries implementable on $\mathcal{T}_{\boldsymbol{\ell}}$ up to output phases by $\mathcal{R}_{\boldsymbol{\ell}}$. The composite is said to be \emph{divisible} if $\ell_r\mid\ell_{r+1}$ for every $1\leq r<\Lambda$. We call $\ell:=\ell_1$ its \emph{base length}.
\end{definition}

\section{Main Results} \label{section:results}

The GBS estimators for approximating Gaussian-weighted integrals described in \cref{subsection:GEPs} require samples from a distribution determined by the covariance matrix $B$. A Takagi decomposition $B=U\Sigma U^T$ specifies the input squeezing parameters through $\Sigma$ and identifies $U$ as the interferometer matrix. We focus on implementing the unitary factor: for a chosen decomposition, realizing $U$ up to output phases is sufficient to obtain the required GBS sampling distribution. Loop-based time-bin interferometers are natural architectures to consider, as they allow many two-mode interactions between separated time bins using few physical components. We restrict our attention to divisible sequential composites, characterize the interferometer matrices implementable on a prescribed composite, and show how to find beamsplitter parameters for any implementable target.

We first introduce the notation used in the characterization theorem. Fix an $m$-mode divisible sequential composite with loop lengths $\boldsymbol{\ell}=(\ell_1,\ldots,\ell_\Lambda)$, where $1\leq\ell_h<m$ for every $1\leq h\leq\Lambda$ and $\ell_h\mid\ell_{h+1}$ for every $1\leq h<\Lambda$. Recall that $\mathcal{R}_{\boldsymbol{\ell}}\subseteq U(m)$ denotes the set of interferometer matrices implementable on $\mathcal{T}_{\boldsymbol{\ell}}$ up to output phases. We write
\begin{equation*}
    S_h\coloneqq\sum_{a=1}^{h}\ell_a,
    \qquad
    L\coloneqq\sum_{h=1}^{\Lambda}(m-\ell_h),
\end{equation*}
where $L$ is the total number of beamsplitters in the optical circuit. For a loop length $\ell$ and a mode index $i \in \{1, \dots, m\}$, define the residue class
\begin{equation*}
    I_\ell(i) \coloneqq \{\, j \in \{1, \dots, m\} \mid j \equiv i \pmod \ell \,\}.
\end{equation*}
For $A \in \CC^{m \times m}$ and index sets $I,J \subseteq \{1, \dots, m\}$, let $A[I,J] \in \CC^{|I| \times |J|}$ denote the submatrix obtained from $A$ by retaining the rows indexed by $I$ and the columns indexed by $J$, in their original order. We use the notation $s:t\coloneqq\{s,\ldots,t\}$, with $s:t=\varnothing$ when $s>t$. The \textit{upper bandwidth} $u(A)$ is the smallest nonnegative integer $k$ such that
\begin{equation*}
    A_{ij} = 0, \quad \text{whenever } \; j > i+k.
\end{equation*}
We call $A$ a \textit{lower Hessenberg matrix} if $u(A) \leq 1$. Our first result characterizes the implementable set through conditions on the entries and submatrices of a target unitary.

\begin{theorem}[Characterization] \label{theorem:characterization}
    Let $\boldsymbol{\ell} = (\ell_1, \dots, \ell_{\Lambda})$ be the loop lengths of the divisible sequential composite with circuit topology $\mathcal{T}_{\boldsymbol{\ell}}$. A target unitary $U \in U(m)$ is implementable on $\mathcal{T}_{\boldsymbol{\ell}}$, i.e., $U \in \mathcal{R}_{\boldsymbol{\ell}}$, if and only if the following conditions hold:
    \begin{enumerate}
        \item The upper bandwidth satisfies,
        \begin{equation*}
            u(U) \leq S_\Lambda.
        \end{equation*}
        \item For all $1 \leq i,j \leq m$,
        \begin{equation*}
            U_{ij} = 0, \quad \mathrm{unless} \;\; j \equiv i \; (\mathrm{mod } \; \ell_1).
        \end{equation*}
        \item For every $2 \leq h \leq \Lambda$ and $1 \leq i \leq m-S_{h-1}-1$,
        \begin{equation*}
            \mathrm{rank}(U[I_{\ell_h}(i), i+S_{h-1}+1:m]) \leq \left\lfloor \frac{m-i}{l_h} \right\rfloor.
        \end{equation*}
    \end{enumerate}
\end{theorem}

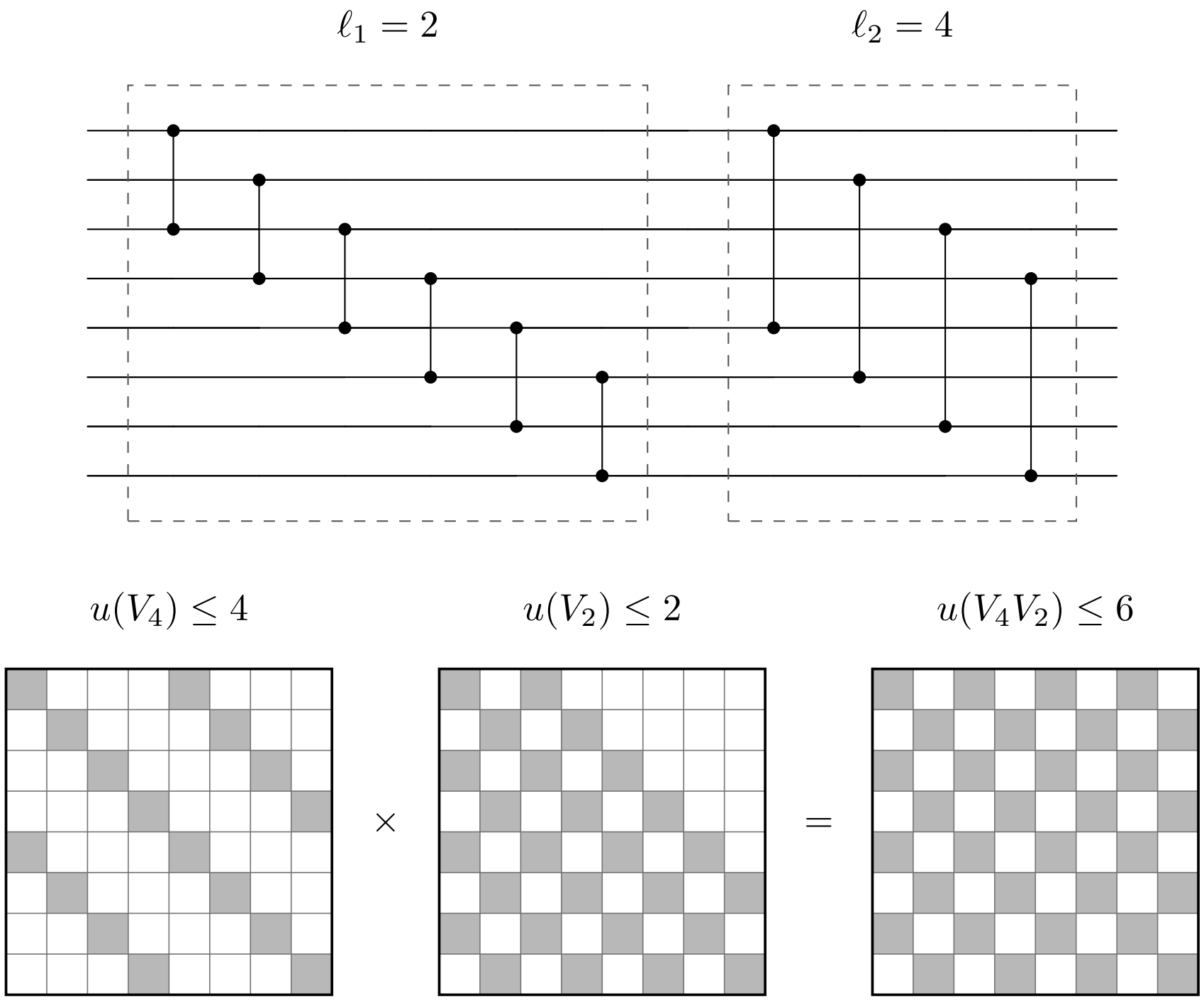
\begin{figure}[!ht]
    \centering
    \begingroup

    \newcommand{\loopbandpattern}[2]{%
        \begin{tikzpicture}[
            x=0.38cm, y=0.38cm,
            baseline=(current bounding box.center)
        ]
            \fill[white] (0,0) rectangle (8,8);
            \foreach \rowindex in {1,...,8}{%
                \foreach \colindex in {1,...,8}{%
                    \pgfmathtruncatemacro{\filledcell}{%
                        (\colindex<=\rowindex+#1)
                        * (mod(abs(\rowindex-\colindex),#2)==0)
                    }%
                    \ifnum\filledcell=1\relax
                        \fill[black!28]
                            (\colindex-1,8-\rowindex)
                            rectangle ++(1,1);
                    \fi
                }%
            }%
            \foreach \k in {1,...,7}{%
                \draw[black!55,line width=0.3pt]
                    (\k,0)--(\k,8) (0,\k)--(8,\k);
            }%
            \draw[black,line width=0.7pt]
                (0,0) rectangle (8,8);
        \end{tikzpicture}%
    }

    \begin{quantikz}[
        row sep={0.46cm,between origins},
        column sep={0.80cm,between origins},
        thin lines
    ]
        \qw
        & \ctrl{2}
          \gategroup[
              wires=8,steps=6,
              style={dashed,draw=black!65,
                     inner xsep=7pt,inner ysep=7pt},
              label style={label position=above,
                           anchor=south,yshift=2pt}
          ]{$\ell_1=2$}
        & \qw & \qw & \qw & \qw & \qw & \qw
        & \ctrl{4}
          \gategroup[
              wires=8,steps=4,
              style={dashed,draw=black!65,
                     inner xsep=7pt,inner ysep=7pt},
              label style={label position=above,
                           anchor=south,yshift=2pt}
          ]{$\ell_2=4$}
        & \qw & \qw & \qw & \qw \\
        \qw
        & \qw & \ctrl{2} & \qw & \qw & \qw & \qw & \qw
        & \qw & \ctrl{4} & \qw & \qw & \qw \\
        \qw
        & \control{} & \qw & \ctrl{2} & \qw & \qw & \qw & \qw
        & \qw & \qw & \ctrl{4} & \qw & \qw \\
        \qw
        & \qw & \control{} & \qw & \ctrl{2} & \qw & \qw & \qw
        & \qw & \qw & \qw & \ctrl{4} & \qw \\
        \qw
        & \qw & \qw & \control{} & \qw & \ctrl{2} & \qw & \qw
        & \control{} & \qw & \qw & \qw & \qw \\
        \qw
        & \qw & \qw & \qw & \control{} & \qw & \ctrl{2} & \qw
        & \qw & \control{} & \qw & \qw & \qw \\
        \qw
        & \qw & \qw & \qw & \qw & \control{} & \qw & \qw
        & \qw & \qw & \control{} & \qw & \qw \\
        \qw
        & \qw & \qw & \qw & \qw & \qw & \control{} & \qw
        & \qw & \qw & \qw & \control{} & \qw
    \end{quantikz}

    \par\vspace{2mm}

    \[
    \begin{array}{@{}c@{\quad}c@{\quad}c@{\quad}c@{\quad}c@{}}
        u(V_4)\leq4 & & u(V_2)\leq2 & & u(V_4V_2)\leq6
        \\[9pt]
        \loopbandpattern{4}{4}
        & \times
        & \loopbandpattern{2}{2}
        & =
        & \loopbandpattern{6}{2}
    \end{array}
    \]

    \endgroup
    \caption{An eight-mode divisible sequential composite with loop lengths $\ell_1=2$ and $\ell_2=4$, and the structural zero patterns of its interferometer matrices. Each connected pair of dots represents a beamsplitter, with operations applied from left to right. A loop of length $\ell$ preserves residue classes modulo $\ell$ and has upper bandwidth at most $\ell$. Thus, $U=V_4V_2$ preserves parity and satisfies that $u(U)\leq u(V_4)+u(V_2)\leq6$ due to sub-additivity of upper bandwidths. Grey entries may be nonzero; white entries vanish for all beamsplitter settings. Parameter dependence is suppressed.}
    \label{fig:loop-structure}
\end{figure}

Conditions (i) and (ii) specify structural zeros imposed by the circuit topology. Condition (i) bounds the upper bandwidth by the sum of the loop lengths, while condition (ii) prevents coupling between modes in different residue classes modulo the base length $\ell_1$. These zero patterns are illustrated in \cref{fig:loop-structure}. Condition (iii) imposes further relations among the remaining entries through rank bounds on specific submatrices. Together, these conditions are sufficient to recover a factorization into optical loops of the prescribed lengths, up to output phases.

The characterization also describes the geometry of the implementable set. Since the vanishing-entry and rank conditions can be expressed as polynomial equations in the real and imaginary parts of the matrix entries, $\mathcal{R}_{\boldsymbol{\ell}}$ is a real algebraic subset of $U(m)$. Although real algebraic sets need not be smooth manifolds, they can be decomposed into a disjoint union of finitely many of them. Their real dimension is defined as the maximum dimension of these manifolds \cite{Bochnak1998}. The following proposition determines its real dimension.
\\\\
\begin{proposition}[Dimension]
\label{prop:dimension}
    Let $\boldsymbol{\ell} = (\ell_1, \dots, \ell_\Lambda)$ be the loop lengths of a divisible sequential composite with implementable interferometers, $\mathcal{R}_{\boldsymbol{\ell}}$. Then
    \begin{equation*}
        \dim_\RR (\mathcal{R}_{\boldsymbol{\ell}}) \leq m + 2\sum_{h = 1}^{\Lambda}(m-\ell_h).
    \end{equation*}
    If the loop lengths are strictly increasing, equality holds.
\end{proposition}

Since strictly increasing divisible loop lengths grow at least geometrically, the dimension formula gives a bound that is uniform over all such choices of loop lengths on $m$ modes. Together with non-density and measure results, this is the content of the following corollary.

\begin{corollary}[Scaling and non-density] \label{cor:dimension_scaling}
    Let $\boldsymbol{\ell} = (\ell_1, \dots, \ell_\Lambda)$ be strictly increasing loop lengths of a divisible sequential composite with implementable interferometers, $\mathcal{R}_{\boldsymbol{\ell}}$. Then 
    \begin{equation*}
        \dim_\RR (\mathcal{R}_{\boldsymbol{\ell}}) = O(m\log m).
    \end{equation*}
    Moreover, for $m \geq 4$, the implementable set is nowhere dense and has Haar measure zero in $U(m)$.
\end{corollary}

These results quantify the restrictions imposed by the circuit topology of divisible sequential composites. For strictly increasing loop lengths, the number of available degrees of freedom remains asymptotically negligible compared with the dimension $m^2$ of $U(m)$. For $m\geq4$, the implementable set is nowhere dense, so no fixed architecture in this family can approximate every target unitary to arbitrary precision. It also has Haar measure zero: a target drawn uniformly at random from $U(m)$, with respect to its normalized Haar measure, is not implementable on the prescribed architecture with probability one.

We now turn to compilation. The proof of theorem \cref{theorem:characterization} develops an algorithm that takes as input the loop lengths $\boldsymbol{\ell}$ of a divisible sequential composite and a target unitary $U \in U(m)$. It determines whether $U$ is implementable on the corresponding circuit topology, i.e., whether $U \in \mathcal{R}_{\boldsymbol{\ell}}$. If so, it returns beamsplitter parameters $\vartheta \in \Theta$ and a diagonal unitary $D \in T^m$ such that
\begin{equation*}
    U = DV_{\boldsymbol{\ell}}(\vartheta).
\end{equation*}
Otherwise, the algorithm reports that the target is not implementable. The following theorem establishes the computational cost of a specific implementation of the algorithm.

\begin{theorem}[Compilation]
\label{theorem:compilation}
    Let $\boldsymbol{\ell} = (\ell_1, \dots, \ell_\Lambda)$ be the loop lengths of a divisible sequential composite on $m$ modes, and let $U \in U(m)$. There exists an algorithm that determines in exact arithmetic whether $U \in \mathcal{R}_{\boldsymbol{\ell}}$ and, if so, returns $\vartheta \in \Theta$ and $D \in T^m$ such that
    \begin{equation*}
        U = DV_{\boldsymbol{\ell}}(\vartheta).
    \end{equation*}
    For strictly increasing loop lengths, the algorithm can be executed in $O(m^3)$ arithmetic operations while requiring $O(m^2)$ memory.
\end{theorem}

The characterization and compilation results concern passive linear interferometers and are independent of the optical input state. In the GBS setting, we apply the compilation algorithm to the unitary factor of a chosen Takagi decomposition of the target sampling matrix. This determines whether that factor is implementable on the prescribed architecture and, if so, provides beamsplitter parameters that realize it up to output phases. Degenerate squeezing parameters introduce additional freedom in the choice of unitary factor, which must be taken into account when determining whether the target sampling matrix can be implemented.

\section{Proof of \cref{theorem:characterization}} \label{section:characterization}

We first prove that conditions 1--3 are necessary for implementability in \cref{lemma:condition_1,lemma:condition_2,lemma:condition_3}. We then prove sufficiency by constructing a factorization of any target unitary satisfying these conditions into optical loops of the prescribed lengths, up to output phases. The construction relies on \cref{lemma:hessenberg_factorization}, which shows that every unitary lower Hessenberg matrix can be realized by an optical loop of length one, up to output phases.

We start with necessity of condition $1$. The upper bandwidth of an optical loop is bounded from above by its length. Intuitively, a loop of length $\ell$ can transfer light from input mode $j$ only to output modes with indices at least $j-\ell$. The following lemma makes this precise. Together with sub-additivity of upper bandwidths, this bound implies that the upper bandwidth of a sequential composite is at most the sum of its loop lengths, as is illustrated in \cref{fig:loop-structure}.

\begin{lemma}[Upper bandwidth bound] \label{lemma:condition_1}
    Let $U \in \mathcal{R}_{\boldsymbol{\ell}}$ be implementable on the sequential composite with $\Lambda \geq 1$ loops and circuit topology $\mathcal{T}_{\boldsymbol{\ell}}$. Then
    \begin{equation*}
        u(U) \leq S_{\Lambda},
    \end{equation*}
    where $S_h \coloneqq \sum_{a=1}^h \ell_h$ is the sum of the first $1 \leq h \leq \Lambda$ loop lengths. In particular, this applies to divisible sequential composites.
\end{lemma}
\begin{proof}
    First we bound the upper bandwidth of an optical loop with interferometer matrix $V_{\ell}(\vartheta_\ell)$, where $\vartheta_\ell$ is the beamsplitter parameters. Let $e_j\in\mathbb{C}^m$ be the $j$-th standard basis vector, and consider
    \begin{equation*}
        v_j := V_{\ell}(\vartheta_\ell)e_j.
    \end{equation*}
    It suffices to show that $(v_j)_i=0$ whenever $i<j-\ell$, which is trivial for $j\leq \ell$. Suppose $j>\ell$. Recall that $V_{\ell}(\vartheta_\ell)$ consists of beamsplitters acting successively on the mode pairs
    \begin{equation*}
        (1,1+\ell),(2,2+\ell),\ldots,(m-\ell,m).
    \end{equation*}
    The first beamsplitter acting nontrivially on $e_j$ is the one mixing modes $j-\ell$ and $j$. It can therefore create a nonzero entry in row $j-\ell$, but none below it. All subsequent beamsplitters act exclusively on modes with indices greater than $j-\ell$, so no nonzero entries below row $j-\ell$ can be created.
    Hence $(v_j)_i=0$ for all $i<j-\ell$, which yields the bound
    \begin{equation*}
        u(V_{\ell}(\vartheta)) \leq \ell.
    \end{equation*}
    Notice that it is independent of the beamsplitter parameters.

    Implementability of $U$ implies that there exists $D \in T^m$ and beamsplitter parameters $\vartheta \in \Theta$ such that $U = DV_{\boldsymbol{\ell}}(\vartheta)$. Left multiplication by diagonal unitaries preserves the upper bandwidth. This combined with sub-additivity implies that
    \begin{equation*}
        u(U) = u(V_{\boldsymbol{\ell}}(\vartheta)) \leq \sum_{a=1}^{\Lambda} \ell_a = S_{\Lambda}.
    \end{equation*}
    Therefore the upper bandwidth of an implementable unitary must be bounded by the sum of loop lengths.
\end{proof}

We now establish necessity of condition $2$. As noted in our discussion of optical loops, a loop of length $\ell$ decomposes into $\ell$ independent chains, one for each residue class modulo $\ell$. In matrix terms, this means that
\begin{equation*}
    (V_\ell(\vartheta_\ell))_{ij}=0, \qquad \text{whenever} \quad i\not\equiv j \pmod \ell.
\end{equation*}
In a divisible sequential composite, every loop length is an integer multiple of the base length. Each beamsplitter therefore couples modes in the same residue class modulo the base length, so the composite preserves each such class. This gives us the second necessary condition for implementability and is illustrated in \cref{fig:loop-structure} for a base length of two.

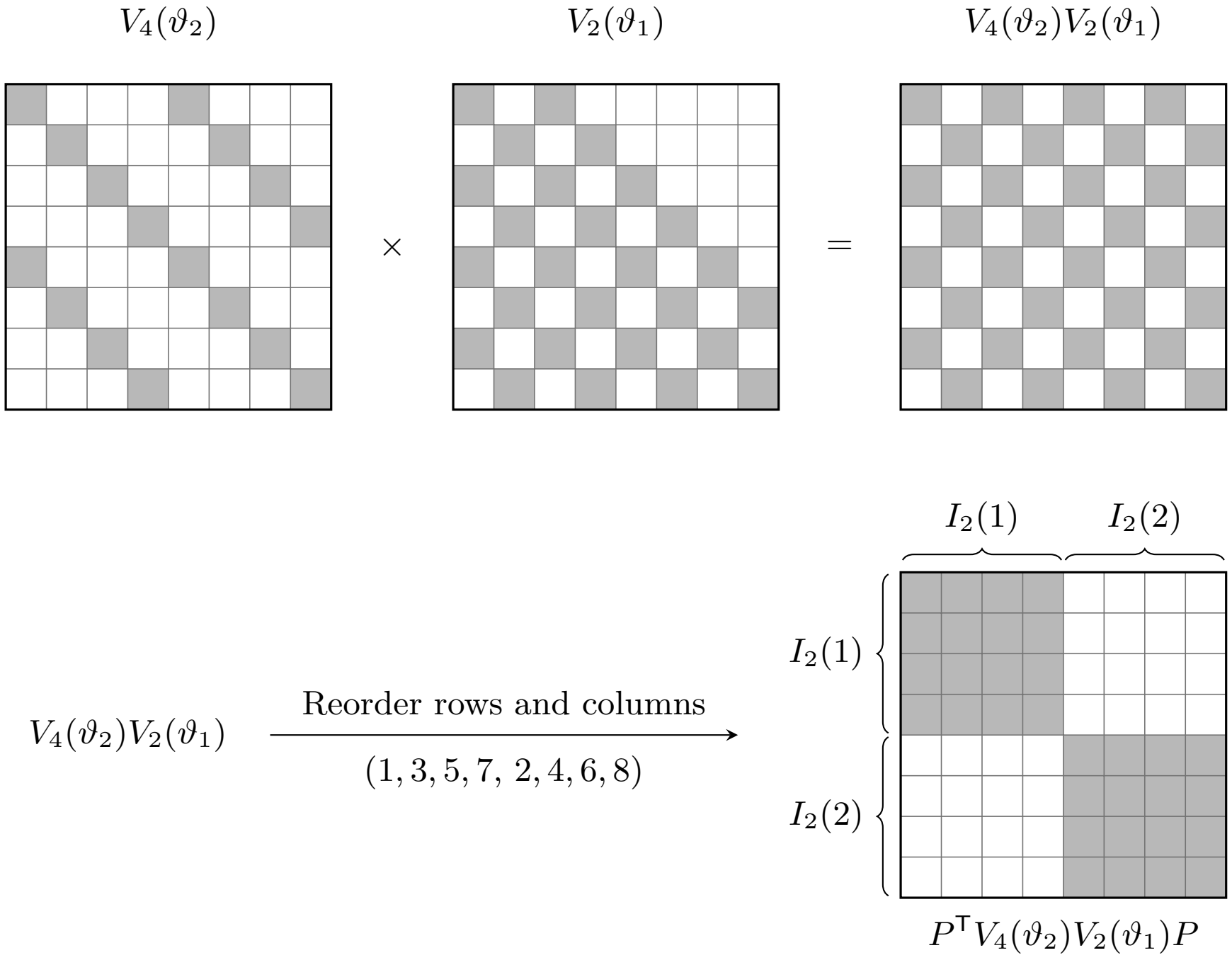
\begin{figure}[!ht]
    \centering
    \begin{tikzpicture}[
        x=3.8mm, y=3.8mm, font=\small,
        index brace/.style={
            decorate, decoration={brace,amplitude=3pt}
        }
    ]
    \path[use as bounding box] (0,0) rectangle (32,24);
    
    \newcommand{\loopgrid}[2]{%
        \begin{scope}[shift={#1}]
            \foreach \rowindex in {1,...,8}{
                \foreach \colindex in {1,...,8}{
                    \pgfmathtruncatemacro{\filledcell}{#2}
                    \ifnum\filledcell=1\relax
                        \fill[black!28]
                            (\colindex-1,1-\rowindex) rectangle ++(1,-1);
                    \fi
                }
            }
            \foreach \k in {1,...,7}{
                \draw[black!55,line width=0.3pt]
                    (\k,0) -- (\k,-8)
                    (0,-\k) -- (8,-\k);
            }
            \draw[line width=0.6pt] (0,0) rectangle (8,-8);
        \end{scope}%
    }
    
    \loopgrid{(1,21.5)}{mod(abs(\rowindex-\colindex),4)==0}
    
    \loopgrid{(12,21.5)}{
        (mod(\rowindex+\colindex,2)==0) && (\colindex<=\rowindex+2)
    }
    
    \loopgrid{(23,21.5)}{mod(\rowindex+\colindex,2)==0}
    
    \node at (5,23)      {$V_4(\vartheta_2)$};
    \node at (16,23)     {$V_2(\vartheta_1)$};
    \node at (27,23)     {$V_4(\vartheta_2)V_2(\vartheta_1)$};
    \node at (10.5,17.5) {$\times$};
    \node at (21.5,17.5) {$=$};
    
    \node at (4,5.5) {$V_4(\vartheta_2)V_2(\vartheta_1)$};
    \draw[-stealth] (7.5,5.5) -- (19,5.5)
        node[midway,above=2pt] {Reorder rows and columns}
        node[midway,below=2pt] {$(1,3,5,7,\,2,4,6,8)$};
    
    \loopgrid{(23,9.5)}{(\rowindex<=4)==(\colindex<=4)}
    \node at (27,0.6) {$P^{\mathsf T} V_4(\vartheta_2)V_2(\vartheta_1) P$};
    
    \foreach \h in {1,2}{
        \pgfmathsetmacro{\xstart}{23+4*(\h-1)}
        \pgfmathsetmacro{\ytop}{9.5-4*(\h-1)}
    
        \draw[index brace]
            (\xstart+0.05,9.8) -- (\xstart+3.95,9.8)
            node[midway,above=3pt] {$I_2(\h)$};
    
        \draw[index brace]
            (22.7,\ytop-3.95) -- (22.7,\ytop-0.05)
            node[midway,left=3pt] {$I_2(\h)$};
    }
    \end{tikzpicture}
    \caption{Sparsity patterns for an eight-mode cascade of loops of lengths $2$ and $4$. Grey entries can be nonzero, and white entries vanish for all beamsplitter settings. The permutation $P$ orders the modes by parity, revealing two diagonal blocks indexed by $I_2(1) \coloneqq \{1,3,5,7\}$ and $I_2(2) \coloneqq \{2,4,6,8\}$.}
    \label{fig:loop-parity-blocks}
\end{figure}

\begin{lemma}[Residue-class structure] \label{lemma:condition_2}
    Let $U \in \mathcal{R}_{\boldsymbol{\ell}}$ be implementable on the divisible sequential composite with base length $\ell_1$ and circuit topology $\mathcal{T}_{\boldsymbol{\ell}}$. Then
    \begin{equation*}
        U_{ij} = 0, \qquad \text{whenever} \quad i\not\equiv j \pmod {\ell_1}.
    \end{equation*}
\end{lemma}
\begin{proof}
    Implementability of $U$ implies that there exists $D \in T^m$ and beamsplitter parameters $\vartheta \in \Theta$ such that $U = DV_{\boldsymbol{\ell}}(\vartheta)$. Following the discussion above, we get that
    \begin{equation*}
        (V_{\boldsymbol{\ell}}(\vartheta))_{ij}=0, \qquad \text{whenever} \quad i\not\equiv j \pmod {\ell_1}.
    \end{equation*}
    Left multiplication by $D$ scales each row with a phase, and therefore preserves these zeroes, thus proving the desired claim.
\end{proof}
Lastly we establish necessity of condition $3$, which concerns relations among the entries of the target unitary that may be nonzero under the first two conditions. These relations follow from the divisibility of the loop lengths and take the form of rank bounds on submatrices. These bounds are closely related to the block structure illustrated in \cref{fig:loop-parity-blocks}. Given a divisible sequential composite with loop lengths $\ell_1, \dots, \ell_\Lambda$, for each $h$, the loops from $h$ onward act unitarily within each residue class modulo $\ell_h$. Thus, if we restrict to all rows in one such class and any fixed set of columns, the resulting submatrix has the same rank before and after these loops.

\begin{lemma}[Rank constraints] \label{lemma:condition_3}
    Let $U \in \mathcal{R}_{\boldsymbol{\ell}}$ be implementable on the divisible sequential composite with loop lengths $\boldsymbol{\ell} = (\ell_1, \dots, \ell_{\Lambda})$ and circuit topology $\mathcal{T}_{\boldsymbol{\ell}}$. For any $h \in \{2, \dots, \Lambda\}$, then
    \begin{equation*}
        \mathrm{rank}(U[I_{\ell_h}(i), i+S_{h-1}+1:m]) \leq \left\lfloor \frac{m-i}{\ell_h} \right\rfloor,
    \end{equation*}
    for all mode indices $i \in \{1, \dots, m - S_{h-1} -1\}$. Here $S_h \coloneqq \sum_{a=1}^\Lambda \ell_a$ is the sum of the first $h$ loop lengths and $k:m \coloneqq \{k, \dots, m\}$ is a subset of mode indices.
\end{lemma}
\begin{proof}
    Implementability of $U$ implies that there exists $D \in T^m$ and $\vartheta \in \Theta$ such that $U = DV$, where $V \coloneqq V_{\boldsymbol{\ell}}(\vartheta)$. For any row and column index sets $I$ and $J$, we have $U[I,J]=D[I,I]V[I,J]$, due to $D$ being diagonal. Since $D[I,I]$ is invertible, the two submatrices $U[I,J]$ and $V[I,J]$ have the same rank. It therefore suffices to prove the rank bounds for $V$.
    
    Fix $2\leq h\leq\Lambda$ and split the product immediately before the $h$th loop:
    \begin{equation*}
        V =
        \underbrace{V_{\ell_\Lambda}(\vartheta_\Lambda)\cdots
                    V_{\ell_h}(\vartheta_h)}_{L_h}
        \underbrace{V_{\ell_{h-1}}(\vartheta_{h-1})\cdots
                    V_{\ell_1}(\vartheta_1)}_{R_h}.
    \end{equation*}
    The divisibility assumption implies that every loop in $L_h$ has length divisible by $\ell_h$, so $L_h$ preserves each residue class modulo $\ell_h$. In matrix terms,
    \begin{equation*}
        (L_h)_{ij} = 0, \qquad \text{whenever} \quad i\not\equiv j \pmod {\ell_h}.
    \end{equation*}
    Therefore, for any mode index $i \in \{1, \dots, m\}$ and index set $J \subseteq \{1, \dots, m\}$, we have that
    \begin{equation*}
        V[I_{\ell_h}(i),J] = L_h[I_{\ell_h}(i), I_{\ell_h}(i)] R_h[I_{\ell_h}(i), J].
    \end{equation*}
    Since $L_h$ is unitary and block diagonal with respect to the residue classes modulo $\ell_h$, each diagonal block $L_h[I_{\ell_h}(i), I_{\ell_h}(i)]$ is unitary. Consequently, for any column index set $J$
    \begin{equation*}
        \mathrm{rank}(V[I_{\ell_h}(i),J]) = \mathrm{rank}(R_h[I_{\ell_h}(i),J]).
    \end{equation*}
    By subadditivity of upper bandwidth
    \begin{equation*}
        u(R_h) \leq \sum_{a=1}^{h-1} u(V_{\ell_a}(\vartheta_a)) \leq \sum_{a=1}^{h-1} \ell_a = S_{h-1}.
    \end{equation*}
    In particular, $(R_h)_{kj} = 0$ whenever $j > k + S_{h-1}$. Thus, for $J = i+S_{h-1}+1:m$, all rows of $R_h[I_{\ell_h}(i), i+S_{h-1}+1:m]$ indexed by $k \leq i$ must vanish. The remaining indices in $I_{\ell_h}(i)$ are $i + \ell_h, i + 2\ell_h, \dots$, of which there are $\lfloor (m-i)/\ell_h \rfloor$. Hence,
    \begin{equation*}
        \mathrm{rank}(V[I_{\ell_h}(i), i+S_{h-1}+1:m]) \leq \left\lfloor \frac{m-i}{\ell_h} \right\rfloor,
    \end{equation*}
    which establishes the desired rank bound.
\end{proof}

To prove sufficiency, we construct a sequence of unitary matrices whose successive products are equivalent to optical loops. The following factorization result will be useful in this construction. The proof adapts the QR-decomposition strategy used in the universal interferometer decompositions of Reck et al. \cite{Reck1994} and Clements et al. \cite{Clements2016}. 

\begin{lemma}[Unitary Hessenberg factorization] \label{lemma:hessenberg_factorization}
    For $n\geq 2$, let $H \in U(n)$ be a lower Hessenberg matrix. Then there exists beamsplitter parameters $\vartheta \in [0,2\pi)^{2(n-1)}$ such that
    \begin{equation*}
        H \sim V_1(\vartheta),
    \end{equation*}
    where $V_1(\vartheta)$ is the interferometer matrix of an $n$-mode optical loop of length one.
\end{lemma}
\begin{proof}
    We eliminate the first superdiagonal of $H$ by right multiplication with adjacent beamsplitters, proceeding from top to bottom. At step $p$, let $x$ and $y$ denote the current entries in positions $(p,p)$ and $(p,p+1)$. Right multiplication by $B_p^* \coloneqq B_{p,p+1}(\theta_p,\phi_p)^*$, changes the entry in position $(p,p+1)$ to
    \begin{equation*}
        xe^{-i\phi_p}\sin\theta_p + y\cos\theta_p.
    \end{equation*}
    Choose $\theta_p$ to align the magnitudes of $x$ and $y$, and choose $\phi_p$ to anti-align their phases, such that they cancel out. Earlier rows have zeros in both columns $p$ and $p+1$, so this rotation preserves previously formed zero entries. After $n-1$ steps, we have that
    \begin{equation*}
        H B_1^* \cdots B_{n-1}^* = D
    \end{equation*}
    is lower triangular and unitary, hence diagonal. Consequently,
    \begin{equation*}
        H = D B_{n-1} \cdots B_1.
    \end{equation*}
    Combine the parameters into $\vartheta \in [0,2\pi)^{2(n-1)}$ and write $V_1(\vartheta) = B_{n-1} \cdots B_1$. Then it follows that $H \sim V_1(\vartheta)$, which finishes the proof.
\end{proof}

We are now in a position to prove \cref{theorem:characterization} using the lemmas above. The proof is constructive and will be the foundation of the compilation algorithm used in the proof of \cref{theorem:compilation}.

\begin{proof}[Proof of \cref{theorem:characterization}]
    Necessity follows from \cref{lemma:condition_1,lemma:condition_2,lemma:condition_3}. It remains to establish sufficiency. Our proof is motivated by the following observation. Consider a divisible sequential composite with interferometer matrix $V_{\boldsymbol{\ell}}(\vartheta)$ and define the partial products
    \begin{equation*}
        L_h \coloneqq V_{\ell_\Lambda}(\vartheta_\Lambda) \cdots V_{\ell_h}(\vartheta_h), \quad 1 \leq h \leq \Lambda,
    \end{equation*}
    with $L_{\Lambda+1} \coloneq I_m$. Since $L_h=L_{h+1}V_{\ell_h}(\vartheta_h)$, unitarity implies that
    \begin{equation*}
        V_{\ell_h}(\vartheta_h)=L_{h+1}^*L_h, \quad 1\leq h\leq\Lambda.
    \end{equation*}
    Thus, the partial products $L_h$ determine the individual loops. Motivated by this observation, we construct a sequence of matrices $T_1, \dots, T_{\Lambda+1}$ satisfying similar structural properties, with boundary conditions $T_1 \coloneqq U$ and $T_{\Lambda+1} = I_m$. We then show that the matrices
    \begin{equation*}
        H_h \coloneqq T_{h+1}^*T_h, \quad 1 \leq h \leq \Lambda,
    \end{equation*}
    are equivalent to optical loops of length $\ell_h$, i.e., $H_h \sim D_h V_{\ell_h}(\vartheta_h)$. Since their product telescopes to the target unitary
    \begin{equation*}
        H_\Lambda \cdots H_1 = U
    \end{equation*}
    it follows from the commutation relations of beamsplitters and phase shifters used in the proof of \cref{prop:gate_choice} that 
    \begin{equation*}
        U = D_\Lambda V_{\ell_\Lambda}(\vartheta_\Lambda) \cdots D_1 V_{\ell_1}(\vartheta_1) = D_\Lambda \cdots D_1 V_{\ell_\Lambda}(\vartheta_\Lambda') \cdots V_{\ell_1}(\vartheta_1'),
    \end{equation*}
    with the prime denoting the change of beamsplitter parameters implied by this. This changes the parameters, but not the circuit topology. If this construction is possible, then it would imply implementability of the target unitary, thus finishing the proof. 
    
    It remains to construct matrices $T_2, \dots, T_\Lambda$ and show that, for each $1 \leq h \leq \Lambda$, the factor $H_h = T_{h+1}^*T_h$ is equivalent to an optical loop of length $\ell_h$. To so do, we need a couple of definitions. Fix $2 \leq h \leq \Lambda$ and a residue class $I \coloneqq I_{\ell_h}(i)$. Write its elements in increasing order as $i_1 < \dots < i_n$, where
    \begin{equation*}
        i_{p+1} = i_p + \ell_h, \quad n \coloneqq |I| = \left\lfloor \frac{m-i_1}{\ell_h} \right\rfloor + 1.
    \end{equation*}
    Write $U = (u_1, \dots, u_m)$ and define
    \begin{equation*}
        E_I \coloneqq \{x\in\CC^m\mid x_j=0 \text{ for all } j\notin I\},
        \qquad
        A_k \coloneqq \operatorname{span}_{\CC}\{u_1,\ldots,u_{\min\{k,m\}}\}.
    \end{equation*}
    For $1 \leq p \leq n$, define
    \begin{equation*}
        C_p^{h,I} \coloneqq E_I \cap A_{i_p+S_{h-1}}.
    \end{equation*}
    Orthonormality of the columns of $U$ implies that the subspace $C_p^{h,I} \subseteq \CC^m$ consists precisely of vectors supported on $I$ that are orthogonal to every column $u_j$ with $j > i_p+S_{h-1}$. The columns of $T_h$ will be chosen from these subspaces.

    We now make two important observations regarding the spaces $C_p^{h,I}$. As $p$ increases, the spaces $A_{i_p+S_{h-1}}$ are nested, so
    \begin{equation*}
        C_1^{h,I} \subseteq C_2^{h,I} \subseteq \dots \subseteq C_n^{h,I}.
    \end{equation*}
    Furthermore, they satisfy $C_p^{h,I} \geq p$ for each $1 \leq p \leq n$. To see this, notice that a vector $x \in E_I$ is determined by its $n$ coordinates $x_I$ on $I$, and the orthogonality conditions defining $C_p^{h,I}$ are precisely $U[I, i_p+S_{h-1}+1]^* \cdot x_I = \boldsymbol{0}$. Therefore
    \begin{align*}
        \mathrm{dim}_{\mathbb{C}}(C_p^{h, I}) &= n - \mathrm{rank}(U[I, i_p+S_{h-1}+1:m]) \\
        &\geq n - \left\lfloor \frac{m-i_p}{l_h} \right\rfloor \\
        &= p.
    \end{align*}
    The inequality follows from condition $(3)$ when the index set $i_p+S_{h-1}+1:m$ is nonempty. When it is empty, the rank is zero and the bound still holds. For the final equality, we observe that $\lfloor (m-i_p)/\ell_h \rfloor$ counts the elements of $I$ strictly greater than $i_p$, of which there are exactly $n-p$.

    Starting from $T_{\Lambda+1} = I_m$, we construct $T_\Lambda, \dots, T_2$ in that order. At step $h$, fix a residue class $I \coloneqq I_{\ell_h}(i)$ and write its elements in increasing order as $i_1 < \dots < i_n$. Let $e_k$ denote the $k$th standard basis vector of $\CC^m$, and write $t_p \coloneqq T_{h+1} e_{i_p}$ for the corresponding columns of $T_{h+1}$. We choose the columns $f_p \coloneqq T_h e_{i_p}$ in order of increasing $p$, such that $f_1, \dots, f_n$ are orthonormal and the following conditions hold for each $1 \leq p \leq n$:
    \begin{enumerate}[label=(\roman*)]
        \item $f_p \in C_p^{h,I}$,
        \item $t_1, \dots, t_{p-1} \in \text{span}_{\mathbb{C}}\{f_1, \dots, f_p\}$.
    \end{enumerate}
    Repeating this construction for every residue class yields the matrix $T_h$. Columns from distinct residue classes have disjoint support, so together they form an orthonormal basis of $\CC^m$, implying that $T_h$ is unitary. Within each residue class, condition (ii) implies that $t_p^*f_q = 0$ whenever $q > p+1$. This lower Hessenberg structure on residue classes will ensure that $H_h = T_{h+1}^*T_h$ is equivalent to an optical loop of length $\ell_h$.

    We start out with an observation. At the initial step $h = \Lambda$, the known matrix $T_{\Lambda+1}$ is the identity. Therefore,
    \begin{equation*}
        t_{p-1} = T_{\Lambda+1} e_{i_{p-1}} = e_{i_{p-1}} \in E_I.
    \end{equation*}
    The upper bandwidth bound in (1) gives $e_j^*u_k = U_{jk} = 0$ whenever $k > j + S_\Lambda$, which implies that $t_{p-1} \in A_{i_{p-1}+S_{\Lambda}}$. Since,
    \begin{equation*}
        i_{p-1} + S_\Lambda = i_{p-1} + S_{\Lambda-1} + \ell_h = i_p + S_{\Lambda-1},
    \end{equation*}
    it follows that $t_{p-1} \in E_I \cap A_{i_p+S_{\Lambda-1}} = C_p^{\Lambda,I}$. For $2 \leq h < \Lambda$ and $2 \leq p \leq n$, let $j = i_{p-1}$ and let $q$ be the position of $j$ in $J = I_{\ell_{h+1}}(j)$. By construction, $t_{p-1} = T_{h+1} e_j \in C_q^{h+1,J} = E_J \cap A_{j+S_h} \subseteq C_p^{h,I}$, since $J \subseteq I$ by divisibility and $j+S_h = i_p+S_{h-1}$. 
    
    We now show how an arbitrary step $2 \leq h \leq \Lambda$ of the construction proceeds. The known matrix is $T_{h+1}$ with columns $t_{p} = T_{h+1} e_{i_p}$. Firstly, choose a unit vector $f_1 \in C_1^{h,I}$, which is possible since $C_1^{h,I} \geq 1$. Then, suppose orthonormal vectors $\{f_1, \dots, f_{p-1}\}$ have been chosen to satisfy (i) and (ii). By construction we have that
    \begin{equation*}
        t_1, \dots, t_{p-2} \in \mathrm{span}_\CC \{f_1, \dots, f_{p-1}\}.
    \end{equation*}
    By the argument in the previous paragraph we have that $t_{p-1} \in C_p^{h,I}$. The orthogonal complement of $t_{p-1}$ with respect to $\mathrm{span}_\CC \{f_1, \dots, f_{p-1}\}$, contains everything $f_p$ needs to account for in order to satisfy (ii). Define,
    \begin{equation*}
        v \coloneqq t_{p-1} - \sum_{q = 1}^{p-1} (f_q^*t_{p-1}) f_q.
    \end{equation*}
    It follows that $v \in C_p^{h,I}$, since $t_{p-1} \in C_p^{h,I}$ and $f_q \in C_q^{h,I} \subseteq C_p^{h,I}$ for $1 \leq q \leq p-1$ by construction. If $\| v \| \neq 0$, set $f_p \coloneqq v/\|v\|$. If $\|v\| = 0$, then $t_{p-1}$ already belongs to $\mathrm{span}_\CC \{f_1, \dots, f_{p-1}\}$. In this case, choose any unit vector
    \begin{equation*}
        f_p \in C_p^{h,I} \cap \bigl(\mathrm{span}_\CC \{f_1, \dots, f_{p-1}\}\bigr)^\perp,
    \end{equation*}
    which is possible since $\mathrm{dim}_\CC(C_p^{h,I}) \geq p$. In either case, $f_p$ is a unit vector orthogonal to the previously chosen columns satisfying (i) and (ii). Repeating this for all residue classes defines $T_h$ and finishes the inductive step.
    
    It remains to show that, for each $1 \leq h \leq \Lambda$, the factor $H_h = T_{h+1}^*T_h$ is equivalent to an optical loop of length $\ell_h$. We first consider $2 \leq h \leq \Lambda$. Fix a residue class $I$ modulo $\ell_h$ and write its elements in increasing order as $i_1 < \dots < i_n$. As before, let $f_q \coloneqq T_h e_{i_q}$ and $t_p = T_{h+1} e_{i_p}$. Then the construction gives that $t_p \in \mathrm{span}_\CC\{f_1, \dots, f_{p+1}\}$. Orthonormality of the vectors $f_q$ therefore implies that
    \begin{equation*}
        (H_h)_{i_pi_q} = t_p^*f_q = 0, \qquad \text{whenever} \quad q > p+1.
    \end{equation*}
    Furthermore, the columns of $T_{h}$ indexed by $I$ are supported on $I$. The same holds for $T_{h+1}$, since $\ell_h \mid \ell_{h+1}$ when $h < \Lambda$ and $T_{\Lambda+1} = I_m$. Consequently,
    \begin{equation*}
        (H_h)_{ij} = 0, \qquad \text{whenever} \quad i \not\equiv j \pmod{\ell_h}
    \end{equation*}
    Thus $H_h$ is block diagonal when rows and columns are ordered according to residue classes modulo $\ell_h$. Since $H_h$ is unitary, each block $H_h[I,I]$ is a unitary lower Hessenberg matrix. 

    For $h = 1$, recall that $T_1 \coloneqq U$, so $H_1 = T_2^*U$. When $\Lambda \geq 2$, the construction of $T_2$, together with $\ell_1 \mid \ell_2$, gives
    \begin{equation*}
        T_2e_{i_p} \in E_I \cap A_{i_p + \ell_1},
    \end{equation*}
    since $S_1 = \ell_1$. When $\Lambda = 1$, the same inclusion follows from $T_2 = I_m$ and the assumed upper bandwidth bound $u(U) \leq \ell_1$. This implies that,
    \begin{equation*}
        (H_1)_{ij} = (T_2e_i)^* u_j = 0, \qquad \text{whenever} \quad j > i+\ell_1.
    \end{equation*}
    Furthermore, condition (2) implies that the $j$th column $u_j$ of $U$ is supported on $I_{\ell_h}(j)$. Since $T_2e_i \in E_{I_{\ell_h}(i)}$ by the previous argument, it follows that
    \begin{equation*}
        (H_1)_{ij} = (T_2e_i)^* u_j = 0, \qquad \text{whenever} \quad j \not\equiv i \pmod{\ell_h}.
    \end{equation*}
    Thus $H_1$ is block diagonal when rows and columns are ordered according to residue classes modulo $\ell_1$, with each block unitary and lower Hessenberg.

    For every $1 \leq h \leq \Lambda$, the matrix $H_h$ is block diagonal, with each block unitary and lower Hessenberg. For each residue class $I$ modulo $\ell_h$, applying \cref{lemma:hessenberg_factorization} gives
    \begin{equation*}
        H_h[I,I] = D_{h,I} V_1(\vartheta_I), \quad D_{h,I} \in T^{|I|},
    \end{equation*}
    where $V_1(\vartheta_I)$ is an $|I|$-mode optical loop of length one, with $\vartheta_I$ its beamsplitter parameters. Consecutive indices within the residue class $I$ differ by $\ell_h$, so the corresponding beamsplitters act on pairs $(j, j+\ell_h)$ of modes. Beamsplitters from different classes act on disjoint modes and therefore commute. The beamsplitters from all blocks can therefore be ordered according to the circuit topology $\mathcal{T}_{\boldsymbol{\ell}}$. Collecting phases of each block into $D_h \in T^m$ we get that
    \begin{equation*}
        H_h = D_h V_{\ell_h}(\vartheta_h)
    \end{equation*}
    where $V_{\ell_h}(\vartheta_h)$ is an optical loop of length $\ell_h$ and $\vartheta_h$ collects the beamsplitter parameters in circuit order. This establishes the desired equivalence, thus finishing the proof.
\end{proof}

\section{Proof of \cref{prop:dimension} and \cref{cor:dimension_scaling}} \label{section:geometric}

We first prove \cref{prop:dimension} and then \cref{cor:dimension_scaling}. Recall that the real dimension of a real algebraic set is the maximum dimension of the strata in a finite smooth semialgebraic stratification. Our dimension argument uses two standard facts. First, the dimension of the image of a semialgebraic map cannot exceed that of its domain. Second, if the domain is a smooth manifold and the map is smooth with an injective differential at some point, the local immersion theorem shows that its image contains a smooth submanifold of the same dimension as the domain. Together, these facts imply equality of dimensions in this case. We apply them to a smooth semialgebraic parametrization of the implementable set by beamsplitter matrices and output phases.

\begin{proof}[Proof of \cref{prop:dimension}]
    Let $L \coloneqq \sum_{h=1}^{\Lambda}(m-\ell_h)$ denote the number of beamsplitters in the divisible sequential composite. To avoid a degeneracy of the angular parametrization $B(\theta, \phi)$ at $\theta = 0$, we write the beamsplitter as
    \begin{equation*}
        B(c, z) = \begin{pmatrix}
            c & -\overline{z} \\ z & c
        \end{pmatrix}, \qquad c \in \RR \text{ and } z \in \CC, \quad c^2 + |z|^2 = 1.
    \end{equation*}
    Its parameter space is therefore the two-dimensional sphere $S^2$. The output phases $T^m = (S^1)^m$ are parametrized by $m$ circles. Therefore, the implementable set is the image of the smooth map
    \begin{equation*}
        F: (S^1)^m \times (S^2)^L \longrightarrow U(m),
    \end{equation*}
    which assigns output phases and beamsplitter parameters to the corresponding interferometer matrix. 
    
    To see that $F$ is semialgebraic, let $d = \mathrm{diag}(d_1, \dots, d_m) \in (S^1)^m$, and let $(c_g, z_g)$ be the coordinates on $S^2$ of the $g$th beamsplitter acting on modes $(i_g,j_g)$. Write $d_k = a_k + ib_k$ for $1 \leq k \leq m$ and $z_g = x_g+iy_g$ for $1 \leq g \leq L$. In these real coordinates $(S^1)^m \times (S^2)^L$ is the subset of $\RR^{2m+3L}$ defined by
    \begin{equation*}
        a_k^2 + b_k^2 = 1 \quad (1 \leq k \leq m), \qquad c_g^2 + x_g^2 + y_g^2 = 1 \quad (1 \leq g \leq L).
    \end{equation*}
    The entries of the matrix product of beamsplitters and phaseshifters defining is a polynomial in these parameters. Thus $F$ is the restriction of a polynomial map to $(S^1)^m \times (S^2)^L$, so it is semialgebraic. Since the domain has real dimension $m + 2L$ it follows that
    \begin{equation*}
        \mathrm{dim}_\RR(\mathcal{R}_{\boldsymbol{\ell}}) \leq m + 2L.
    \end{equation*}
    Since every factor in the circuit product at $p$ equals the identity, differentiating with respect to a parameter gives the derivative of the corresponding factor alone. Write 
    Now suppose that the loop lengths are strictly increasing. Let $p \in (S^1)^m \times (S^2)^L$ be the identity configuration for which we have that $d_k = 1$ for all $1 \leq k \leq m$ and $(c_g,z_g) = (1, 0)$ for all $1 \leq g \leq L$. Near $p$ we choose the chart with
    \begin{equation*}
        c_g = \sqrt{1-x_g^2-y_g^2} \quad \text{and} \quad a_k = \sqrt{1-b_k^2}.
    \end{equation*}
    Thus $(x_g,y_g)$ are local coordinates for the $g$th beamsplitter and $b_k$ is a local coordinate of the $k$th output phase. Write $E_{ij}$ for the matrix with $1$ in the $(i,j)$th entry and $0$ everywhere else. Then
    \begin{equation*}
        \left.\frac{\partial F}{\partial x_g}\right|_{p} = E_{j_gi_g} - E_{i_gj_g}, \quad
        \left.\frac{\partial F}{\partial y_g}\right|_{p} = i(E_{j_gi_g} + E_{i_gj_g}), \quad
        \left.\frac{\partial F}{\partial d_k}\right|_{p} = iE_{kk}.
    \end{equation*}
    Since the loop lengths are strictly increasing, no two beamsplitters act on the same mode pairs. Therefore, all the $m + 2L$ tangent vectors we just computed are linearly independent over $\RR$. Thus $dF$ has full rank at the identity configuration, and the immersion theorem gives
    \begin{equation*}
        \mathrm{dim}_\RR(\mathcal{R}_{\boldsymbol{\ell}}) \geq m + 2L.
    \end{equation*}
    The two bounds combined implies equality for strictly increasing loop lengths.
\end{proof}

\begin{proof}[Proof of \cref{cor:dimension_scaling}]
    Since the loop lengths are strictly increasing and satisfy $\ell_h \mid \ell_{h+1}$, we have $\ell_{h+1} \geq 2\ell_h$. Therefore,
    \begin{equation*}
        2^{\Lambda-1}\ell_1 \leq \ell_\Lambda \leq m-1,
    \end{equation*}
    which gives
    \begin{equation*}
        \Lambda \leq 1 + \left\lfloor \log_2(\frac{m-1}{\ell_1}) \right\rfloor.
    \end{equation*}
    Each loop is at least twice as long as the previous one, while every loop length is smaller than $m$. Thus the number of loops grows at most logarithmically in $m$. Since the total number of beamsplitters satisfy
    \begin{equation*}
        L = \sum_{h=1}^{\Lambda}(m-\ell_h) \leq \Lambda m,
    \end{equation*}
    \cref{prop:dimension} implies that
    \begin{align*}
        \dim_\RR (\mathcal{R}_{\boldsymbol{\ell}}) &= m + 2L \\
        &\leq (2\Lambda + 1)m \\
        &\leq 3m + 2m\left\lfloor \log_2(\frac{m-1}{\ell_1}) \right\rfloor \\
        &\leq 3m + 2(m\log_2m - m\log_2\ell_1) \\
        &= O(m\log m),
    \end{align*}
    where we used $\ell_1 \geq 1$. This proves the scaling statement.
    
    For the remaining statements, assume $m \geq 4$. A divisible sequential composite with strictly increasing loop lengths cannot contain both loop lengths $2$ and $3$, so at least one of these is absent. Since both belong to $\{1, \dots, m-1\}$ and contribute a positive term to the sum below, we obtain
    \begin{equation*}
        L = \sum_{h=1}^\Lambda(m-\ell_h) < \sum_{k=1}^{m-1}(m-k) = \frac{m(m-1)}{2}.
    \end{equation*}
    Consequently,
    \begin{equation*}
        \dim_\RR(\mathcal{R}_{\boldsymbol{\ell}}) = m + 2L < m + 2\frac{m(m-1)}{2} = m^2 = \dim_\RR(U(m)).
    \end{equation*}
    Each manifold in the disjoint union defining $\mathcal{R}_{\boldsymbol{\ell}}$ therefore has dimension strictly smaller than $U(m)$ and hence has Haar measure zero. Their finite union, $\mathcal{R}_{\boldsymbol{\ell}}$, also has Haar measure zero. Since every nonempty open subset of $U(m)$ has strictly positive Haar measure, it follows that $\mathcal{R}_{\boldsymbol{\ell}}$ has empty interior.

    Moreover, $\mathcal{R}_{\boldsymbol{\ell}}$ is the continuous image of the compact parameter space $(S^1)^m \times (S^2)^L$ introduced in the proof of \cref{prop:dimension}. It is therefore compact and hence closed in the Hausdorff space $U(m)$. Consequently,
    \begin{equation*}
        \mathrm{int}_{U(m)}(\overline{\mathcal{R}_{\boldsymbol{\ell}}}) = \mathrm{int}_{U(m)}(\mathcal{R}_{\boldsymbol{\ell}}) = \varnothing.
    \end{equation*}
    Thus $\mathcal{R}_{\boldsymbol{\ell}}$ is nowhere dense in $U(m)$.
\end{proof}

\section{Proof of \cref{theorem:compilation}}
\label{section:compilation}

We formulate the construction in the sufficiency proof of \cref{theorem:characterization} as an explicit compilation algorithm. We retain the notation introduced there, in particular the subspaces $C_p^{h,I}$ and the matrices $T_h$, and describe how to compute these objects and recover the beamsplitter parameters. The components of the algorithm are outlined below and formally presented in \cref{alg:compilation}.

\paragraph{Computing bases and ranks.} Fix $2\leq h\leq\Lambda$ and a residue class $I=I_{\ell_h}(r)=\{i_1<\cdots<i_n\}$. Throughout the computations within this class, we identify vectors supported on $I$ with their restrictions to its $n$ indices, and thus view $C_p^{h,I}$ as a subspace of $\CC^n$. Write
\begin{equation*}
    X\coloneqq U[I,1:m]=(x_1,\ldots,x_m).
\end{equation*}
Since $XX^*=I_n$, applying Gram-Schmidt to the columns $x_m,\ldots,x_1$ in this order, produces an orthonormal basis $Q=(q_1,\ldots,q_n)$ of $\CC^n$. The basis vectors are listed in order of acceptance, so
\begin{equation*}
    \mathrm{span}_\CC\{x_{k+1},\ldots,x_m\}
    =
    \mathrm{span}_\CC\{q_1,\ldots,q_{\rho(k)}\},
\end{equation*}
where
\begin{equation*}
    \rho(k)\coloneqq\operatorname{rank}(U[I,k+1:m]),
    \qquad 0\leq k\leq m.
\end{equation*}
We denote this procedure by \textsc{BackwardBasis}, which returns $Q$ and the ranks $\rho(k)$. For $1\leq p\leq n$, let
\begin{equation*}
    k_p\coloneqq\min\{m,i_p+S_{h-1}\},
    \qquad
    \rho_p\coloneqq\rho(k_p).
\end{equation*}
By the definition of $C_p^{h,I}$, we have
\begin{equation*}
    C_p^{h,I}
    =
    \mathrm{span}_\CC\{q_{\rho_p+1},\ldots,q_n\}.
\end{equation*}
Since $\lfloor(m-i_p)/\ell_h\rfloor=n-p$, condition~(iii) of \cref{theorem:characterization} requires
\begin{equation*}
    n-\rho_p\geq p,
    \qquad 1\leq p\leq n.
\end{equation*}
Thus, these computations allow us to check condition $3$ and represent orthonormal bases for all the nested subspaces using a single matrix $Q$.

\paragraph{Constructing the matrices $T_h$.}
Suppose that the rank bounds hold. Let $(t_1,\ldots,t_n)$ be the columns of $T_{h+1}[I,I]$. We construct the columns $(f_1,\ldots,f_n)$ of $T_h[I,I]$ as in the sufficiency part of the proof of
\cref{theorem:characterization}.

Let $F_{p-1}\coloneqq(f_1,\ldots,f_{p-1})$ contain the previously chosen columns. For $p\geq2$, compute the residual
\begin{equation*}
    v_p\coloneqq
    (I_n-F_{p-1}F_{p-1}^*)t_{p-1},
\end{equation*}
If $v_p\neq0$, we set $f_p=v_p/\|v_p\|$. Otherwise, we choose a unit vector in $C_p^{h,I}$ orthogonal to the preceding columns. To make this choice efficiently, we maintain the residual matrix
\begin{equation*}
    R_p\coloneqq(I_n-F_{p-1}F_{p-1}^*)Q,
\end{equation*}
initialized by $R_1=Q$. In the case $v_p=0$, we choose
a column of maximal norm among the columns of $R_p$ indexed
by $\rho_p+1,\ldots,n$, and normalize it.

After choosing $f_p$, in either case, the residual matrix is updated by
\begin{equation*}
    R_{p+1}=R_p-f_p(f_p^*Q).
\end{equation*}
This avoids recomputing the projections of the basis vectors at each step. We denote this procedure by \textsc{ConstructColumns}. It takes
$T_{h+1}[I,I]$, $Q$ and $\rho_1, \dots, \rho_n$ as input and
returns the block $T_h[I,I]$.

\paragraph{Recovering the beamsplitter parameters.}
Having constructed the matrices $T_h$ for $1 \leq h \leq \Lambda$, we form
\begin{equation*}
    H_h\coloneqq T_{h+1}^*T_h,
    \qquad 1\leq h\leq\Lambda.
\end{equation*}
By the sufficiency proof, the blocks of $H_h$ corresponding to residue classes modulo $\ell_h$ are unitary lower Hessenberg matrices. The routine \textsc{LoopFactors} applies the elimination procedure of \cref{lemma:hessenberg_factorization} to these blocks, returning parameters $\vartheta_h$ and $D_h\in T^m$ such that
\begin{equation*}
    H_h=D_hV_{\ell_h}(\vartheta_h).
\end{equation*}
The parameters recovered from the individual blocks are placed in their corresponding positions in the circuit topology $\mathcal{T}_{\ell_h}$.

Finally, the routine \textsc{CollectPhases} uses the commutation relation
\begin{equation*}
    B_{ij}(\theta,\phi) \Delta = \Delta B_{ij}(\theta,\phi+\alpha_i-\alpha_j), \quad \Delta = \mathrm{diag}(e^{i\alpha_1}, \dots, e^{i\alpha_m}),
\end{equation*}
to move the diagonal factors to the left in the product $U = H_\Lambda \cdots H_1$, adjusting the beamsplitter phases without changing the circuit topology. The routine returns the adjusted beamsplitter parameters $\vartheta$ and $D = D_\Lambda \cdots D_1$.
\\\\
We are now ready to prove correctness of \cref{alg:compilation} in exact arithmetic and bound its computational complexity and memory requirements.
\begin{algorithm}[!ht]
    \caption{Compilation on divisible sequential composites}
    \label{alg:compilation}
    \small
    \begin{algorithmic}[1]
        \Require A target $U\in U(m)$ and divisible loop lengths
                 $\boldsymbol{\ell}=(\ell_1,\ldots,\ell_\Lambda)$.
        \Ensure Parameters $\vartheta$ and $D\in T^m$ satisfying
                $U=DV_{\boldsymbol{\ell}}(\vartheta)$,
                or \textsc{Not implementable}.

        \State Compute $S_h=\sum_{a=1}^{h}\ell_a$
               for $h=1,\ldots,\Lambda$.

        \Statex \vspace{0.5em}
        \textit{\# Check the structural zero conditions.}
        \If{$U$ fails condition~(i) or~(ii) of
            \cref{theorem:characterization}}
            \State \Return \textsc{Not implementable}
        \EndIf

        \Statex \vspace{0.5em}
        \textit{\# Check the rank bounds and construct the unitaries $T_h$.}
        \State $T_1\gets U$, \quad $T_{\Lambda+1}\gets I_m$
        \For{$h=\Lambda,\ldots,2$}
            \State $T_h \gets \boldsymbol{0}_{m \times m}$
            \For{$r=1,\ldots,\ell_h$}
                \State $I\gets I_{\ell_h}(r)$,
                       with $I=\{i_1<\cdots<i_n\}$
                \State $(Q,\rho)\gets$
                       \Call{BackwardBasis}{$U[I,1:m]$}
                \State $\rho_p\gets
                    \rho(\min\{m,i_p+S_{h-1}\})$
                    for $p=1,\ldots,n$
                \If{$n-\rho_p<p$ for some $p\in\{1,\ldots,n\}$}
                    \State \Return \textsc{Not implementable}
                \EndIf
                \State $T_h[I,I]\gets$
                    \Call{ConstructColumns}
                    {$T_{h+1}[I,I],Q,(\rho_p)_{p=1}^n$}
            \EndFor
        \EndFor

        \Statex \vspace{0.5em}
        \textit{\# Recover the loop parameters.}
        \For{$h=1,\ldots,\Lambda$}
            \State $H_h\gets T_{h+1}^*T_h$
                \Comment{Computed blockwise}
            \State $(\vartheta_h,D_h)\gets$
                   \Call{LoopFactors}{$H_h,\ell_h$}
        \EndFor

        \Statex \vspace{0.5em}
        \textit{\# Collect the phases at the output.}
        \State $(\vartheta,D)\gets$
            \Call{CollectPhases}
            {$(\vartheta_h,D_h)_{h=1}^{\Lambda},\boldsymbol{\ell}$}
        \State \Return $(\vartheta,D)$
    \end{algorithmic}
\end{algorithm}

\begin{proof}[Proof of \cref{theorem:compilation}]
    We first establish the correctness of \cref{alg:compilation}. The algorithm decides implementability by checking conditions~1--3 of \cref{theorem:characterization} during its execution. For implementable targets, it follows the construction in the sufficiency proof of \cref{theorem:characterization} to obtain the required factorization. It remains to verify that the rule for choosing a column when $v_p=0$ in the routine \textsc{ConstructColumns} is well defined.

    Since the subspaces $C_p^{h,I}$ are nested, the previously chosen columns $f_1,\ldots,f_{p-1}$ belong to $C_p^{h,I}$. Consequently, the columns of $R_p$ indexed by $\rho_p+1,\ldots,n$ also belong to $C_p^{h,I}$ and are orthogonal to $f_1,\ldots,f_{p-1}$. Writing
    \begin{equation*}
        d_p=n-\rho_p=\dim_\CC C_p^{h,I}\geq p,
    \end{equation*}
    orthonormality gives
    \begin{equation*}
        \sum_{j=\rho_p+1}^n\|R_pe_j\|^2
        =
        d_p-p+1.
    \end{equation*}
    Consequently,
    \begin{equation*}
        \max_{\rho_p+1\leq j\leq n}\|R_pe_j\|
        \geq
        \sqrt{\frac{d_p-p+1}{d_p}}
        \geq\frac{1}{\sqrt{p}}.
    \end{equation*}
    Thus, the selected column can always be normalized, yielding a unit vector in $C_p^{h,I}$ orthogonal to the preceding columns, as required by the sufficiency proof. This establishes correctness in exact arithmetic.

    We now analyze the arithmetic complexity. The initial checks of condition (i) and (ii) require $O(m^2)$ operations, while the sums of loop lengths $S_h$ can be computed in $O(\Lambda)$ operations. Fix a residue class of size $n$. All computations within this class are performed in $\CC^n$, identifying vectors supported on the class with their restrictions to its $n$ indices. The routine \textsc{BackwardBasis} projects $m$ vectors in $\CC^n$, projecting each against at most $n$ previously accepted orthonormal vectors. Therefore, it requires $O(mn^2)$ operations. Computing ranks and checking condition (iii) contributes no additional asymptotic cost.

    To implement \textsc{ConstructColumns}, we have to choose $n$ orthonormal vectors. At each step $1 \leq p \leq n$, there are two possible scenarios. Either $f_p$ is fixed and requires $O(n^2)$ operations to compute, or we are free to choose the maximal norm residual among the columns of $R_p$ indexed by $\rho(k_p)+1, \dots, n$. This costs at most $O(n^2)$ operations. After choosing $f_p$ in either case, the residual matrix is updated by
    \begin{equation*}
        R_{p+1} = R_p - f_p(f_p^*Q),
    \end{equation*}
    at a cost of $O(n^2)$ operations. Since there are $n$ steps, \textsc{ConstructColumns} requires $O(n^3)$ operations.

    The factors $H_h = T_{h+1}^*T_h$ for $1 \leq h \leq \Lambda$ can be computed blockwise using
    \begin{equation*}
        H_h[I,I] = T_{h+1}[I,I]^*T_h[I,I].
    \end{equation*}
    Forming a block of size $n$ costs $O(n^3)$ operations. Applying the \textsc{LoopFactor} procedure uses at most $n-1$ beamsplitter eliminations, each acting nontrivially on two columns of length $n$, and thus costs $O(n^2)$ operations.

    Since $n \leq m$, the number of operations associated with each residue class is bounded by $O(mn^2)$. Summing over all classes and all $1 \leq h \leq \Lambda$ gives
    \begin{equation*}
        O\left( m\sum_{h=1}^{\Lambda}\sum_{r=1}^{\ell_h}n_{h,r}^2 \right) = O(m^3).
    \end{equation*}
    Finally, let the number of beamsplitters be denoted by
    \begin{equation*}
        L \coloneqq \sum_{h=1}^{\Lambda}(m-\ell_h) \leq m\Lambda.
    \end{equation*}
    The routine \textsc{CollectPhases} requires $O(m\Lambda+L)$ operations to multiply all phase factors and update the beamsplitter parameters. Since $\Lambda \leq m-1$ this costs $O(m^2)$ operations. The total arithmetic complexity of the entire algorithm is therefore $O(m^3)$.

    We now analyze the memory requirements. Storing the input $U$ requires $O(m^2)$ memory. For the matrices $T_2, \dots, T_{\Lambda}$ we only store the residue class blocks, which has the following memory requirement
    \begin{equation*}
        O(\sum_{h=2}^{\Lambda}\sum_{r=1}^{\ell_h}n_{h,r}^2) = O(m^2).
    \end{equation*}
    The matrices $X, Q, F_{p-1}$ and $R_p$ used in the computations, together with the rank data, require at most $O(m^2)$ memory. Each basis $\mathcal{B}_p$ is represented as a subset of columns in $Q$, rather than a separate copy of vectors. The factors $H_h$ are formed and factored into beamsplitters one at a time, using intermediate $O(m^2)$ memory, that can be removed before proceeding to the next one. Storing the gate parameters and the diagonal matrices $D_h$ requires
    \begin{equation*}
        O(m\Lambda + L) = O(m^2)
    \end{equation*}
    memory. The total memory requirement for the entire algorithm is therefore $O(m^2)$. If the algorithm terminates early, both the arithmetic and the memory bounds still holds.
\end{proof}

\section{Discussion and Conclusion} \label{section:conclusion}

In this paper, we characterized the passive linear interferometers implementable on divisible sequential composites, up to output phases. For fixed loop lengths, implementability is determined by an upper-bandwidth bound, preservation of residue classes modulo the base length, rank bounds on specific submatrices of the target unitary. By proving that these conditions are necessary and sufficient, we made the restrictions imposed by the circuit topology explicit.

The characterization identifies the set of implementable interferometers as a real algebraic subset of $U(m)$. We obtain an upper bound on its real dimension and proved that this bound is attained when the loop lengths are strictly increasing. Under this assumption, the dimension is $O(m\log m)$, uniformly over all such choices of loop lengths, and is therefore asymptotically negligible compared to the dimension $m^2$ of $U(m)$. For $m \geq 4$, the implementable set is also nowhere dense and has Haar measure zero in $U(m)$. Thus, no fixed architecture in this family can approximate every target unitary to arbitrary precision. These results concern the implementable interferometers and do not, by themselves, determine the complexity of sampling from the corresponding photon distributions.

Based on the proof of \cref{theorem:characterization} we developed a compilation algorithm, that given a divisible sequential composite and an implementable unitary, determines whether it is implementable and, if so, returns the beamsplitter parameters that realizes it up to output phases. Correctness of the algorithm in exact arithmetic holds for all divisible loop lengths. For strictly increasing loop lengths, we proved that the algorithm that can be executed in $O(m^3)$ arithmetic operations while requiring $O(m^2)$ memory.

Although GBS motivates this work, the characterization and compilation concerns passive linear interferometers independent of the optical input state. For GBS we apply the compilation algorithm on the unitary factor of a chosen Takagi decomposition of the target sampling matrix. If the factor is implementable, then the beamsplitter parameters, together with the squeezing parameters, realize the target sampling distribution. The unitary factor will not be unique for degenerate squeezing parameters. Consequently, failure to implement one factor does not necessarily rule out the existence of an implementable alternative. Determining whether a target sampling matrix admits a Takagi decomposition with an implementable unitary factor is a question beyond this paper.

Several directions remain for future work. First, it would be interesting to investigate whether the structural zeros and rank bounds can be exploited to improve classical simulation algorithms. Second, an important direction is to develop a corresponding theory of characterization and compilation for general sequential composites and hybrid architectures combining optical loops with spatial interferometers, where the nested residue-class structure can no longer be assumed. Finally, we would like to identify useful applications for specific divisible sequential composites, such as the approximation of practically relevant Gaussian-weighted integrals \cite{Andersen2025first,Andersen2025second}, and use the necessary and sufficient conditions to certify the implementability of the corresponding interferometer encodings.

\subsection*{Disclosure of AI use.} 
AI has been used in the following tasks. To sharpen the idea underlying the proof of sufficiency in \cref{theorem:characterization}. After drafting all the proofs, it was used to help streamline the arguments, clarify the mathematical exposition, identify potential errors, and generate TikZ figures. The authors take full responsibility of the content of this paper.

\printbibliography

@article{Reck1994,
    author  = {Reck, Michael and Zeilinger, Anton and
               Bernstein, Herbert J. and Bertani, Philip},
    title   = {Experimental realization of any discrete
               unitary operator},
    journal = {Physical Review Letters},
    volume  = {73},
    number  = {1},
    pages   = {58--61},
    year    = {1994},
    doi     = {10.1103/PhysRevLett.73.58}
}

@article{Clements2016,
    author  = {Clements, William R. and Humphreys, Peter C.
               and Metcalf, Benjamin J. and
               Kolthammer, W. Steven and Walmsley, Ian A.},
    title   = {Optimal design for universal multiport
               interferometers},
    journal = {Optica},
    volume  = {3},
    number  = {12},
    pages   = {1460--1465},
    year    = {2016},
    doi     = {10.1364/OPTICA.3.001460}
}

@article{Killoran2019,
    author  = {Killoran, Nathan and Izaac, Josh and
               Quesada, Nicol{\'a}s and Bergholm, Ville and
               Amy, Matthew and Weedbrook, Christian},
    title   = {Strawberry Fields: A Software Platform for
               Photonic Quantum Computing},
    journal = {Quantum},
    volume  = {3},
    pages   = {129},
    year    = {2019},
    doi     = {10.22331/q-2019-03-11-129}
}

@article{GoubaultdeBrugiere2026,
    author  = {Goubault de Brugi{\`e}re, Timoth{\'e}e and
               Mezher, Rawad and
               Currie, Sebastian and
               Mansfield, Shane},
    title   = {Designs of linear optical interferometers
               with minimal depth and component count},
    journal = {Physical Review A},
    volume  = {113},
    number  = {3},
    pages   = {033512},
    year    = {2026},
    doi     = {10.1103/llc6-g2f9}
}

@article{Motes2014,
  title = {Scalable Boson Sampling with Time-Bin Encoding Using a Loop-Based Architecture},
  author = {Motes, Keith R. and Gilchrist, Alexei and Dowling, Jonathan P. and Rohde, Peter P.},
  journal = {Physical Review Letters},
  volume = {113},
  pages = {120501},
  year = {2014},
  doi = {10.1103/PhysRevLett.113.120501}
}

@article{Sund2024,
  title = {Hardware requirements for realizing a quantum advantage with deterministic single-photon sources},
  author = {Sund, Patrik I. and Uppu, Ravitej and Paesani, Stefano and Lodahl, Peter},
  journal = {Physical Review A},
  volume = {109},
  pages = {042613},
  year = {2024},
  doi = {10.1103/PhysRevA.109.042613}
}

@article{Lubash2018,
  title = {Tensor network states in time-bin quantum optics},
  author = {Lubasch, Michael and Valido, Antonio A. and Renema, Jelmer J. and Kolthammer, W. Steven and Jaksch, Dieter and Kim, M. S. and Walmsley, Ian and Garc{\'{\i}}a-Patr{\'o}n, Ra{\'u}l},
  journal = {Physical Review A},
  volume = {97},
  pages = {062304},
  year = {2018},
  doi = {10.1103/PhysRevA.97.062304}
}

@article{Novak2025,
  doi = {10.22331/q-2025-11-17-1915},
  title = {Boundaries for quantum advantage with single photons and loop-based time-bin interferometers},
  author = {Nov{\'{a}}k, Samo and Roberts, David D. and Makarovskiy, Alexander and Garc{\'{i}}a-Patr{\'{o}}n, Ra{\'{u}}l and Clements, William R.},
  journal = {{Quantum}},
  volume = {9},
  pages = {1915},
  year = {2025}
}

@article{Deshpande2022,
  author = {Abhinav Deshpande  and Arthur Mehta  and Trevor Vincent  and Nicolás Quesada  and Marcel Hinsche  and Marios Ioannou  and Lars Madsen  and Jonathan Lavoie  and Haoyu Qi  and Jens Eisert  and Dominik Hangleiter  and Bill Fefferman  and Ish Dhand },
  title = {Quantum computational advantage via high-dimensional Gaussian boson sampling},
  journal = {Science Advances},
  volume = {8},
  number = {1},
  pages = {eabi7894},
  year = {2022},
  doi = {10.1126/sciadv.abi7894}
}

@article{Madsen2022,
    author  = {Madsen, Lars S. and Laudenbach, Fabian and
               Askarani, Mohsen Falamarzi and Rortais, Fabien and
               Vincent, Trevor and Bulmer, Jacob F. F. and
               Miatto, Filippo M. and Neuhaus, Leonhard and
               Helt, Lukas G. and Collins, Matthew J. and
               Lita, Adriana E. and Gerrits, Thomas and
               Nam, Sae Woo and Vaidya, Varun D. and
               Menotti, Matteo and Dhand, Ish and
               Vernon, Zachary and Quesada, Nicol{\'a}s and
               Lavoie, Jonathan},
    title   = {Quantum computational advantage with a
               programmable photonic processor},
    journal = {Nature},
    volume  = {606},
    number  = {7912},
    pages   = {75--81},
    year    = {2022},
    doi     = {10.1038/s41586-022-04725-x}
}

@article{Oh2024,
    author  = {Oh, Changhun and
               Liu, Minzhao and
               Alexeev, Yuri and
               Fefferman, Bill and
               Jiang, Liang},
    title   = {Classical algorithm for simulating
               experimental Gaussian boson sampling},
    journal = {Nature Physics},
    volume  = {20},
    number  = {9},
    pages   = {1461--1468},
    year    = {2024},
    doi     = {10.1038/s41567-024-02535-8}
}

@misc{Andersen2025first,
      title={Using Gaussian Boson Samplers to Approximate Gaussian Expectation Problems}, 
      author={Jørgen Ellegaard Andersen and Shan Shan},
      year={2025},
      eprint={2502.19336},
      archivePrefix={arXiv},
      primaryClass={quant-ph}
}

@misc{Andersen2025second,
      title={Estimating the Percentage of GBS Advantage in Gaussian Expectation Problems}, 
      author={Jørgen Ellegaard Andersen and Shan Shan},
      year={2025},
      eprint={2502.19362},
      archivePrefix={arXiv},
      primaryClass={quant-ph}
}

@book{Bochnak1998,
    author    = {Bochnak, Jacek and Coste, Michel and
                 Roy, Marie-Fran{\c{c}}oise},
    title     = {Real Algebraic Geometry},
    series    = {Ergebnisse der Mathematik und ihrer
                 Grenzgebiete. 3. Folge},
    volume    = {36},
    publisher = {Springer},
    year      = {1998},
    doi       = {10.1007/978-3-662-03718-8}
}

@article{Taballione2021,
  author  = {Taballione, Caterina and
             van der Meer, Reinier and
             Snijders, Henk J. and
             Hooijschuur, Peter and
             Epping, J{\"o}rn P. and
             de Goede, Michiel and
             Kassenberg, Ben and
             Venderbosch, Pim and
             Toebes, Chris and
             van den Vlekkert, Hans and
             Pinkse, Pepijn W. H. and
             Renema, Jelmer J.},
  title   = {A universal fully reconfigurable 12-mode quantum
             photonic processor},
  journal = {Materials for Quantum Technology},
  year    = {2021},
  volume  = {1},
  number  = {3},
  pages   = {035002},
  doi     = {10.1088/2633-4356/ac168c}
}

@article{Hamilton2017,
    author  = {Hamilton, Craig S. and
               Kruse, Regina and
               Sansoni, Linda and
               Barkhofen, Sonja and
               Silberhorn, Christine and
               Jex, Igor},
    title   = {{Gaussian} boson sampling},
    journal = {Physical Review Letters},
    volume  = {119},
    number  = {17},
    pages   = {170501},
    year    = {2017},
    doi     = {10.1103/PhysRevLett.119.170501}
}

@article{Aaronson2013,
    author  = {Aaronson, Scott and
               Arkhipov, Alex},
    title   = {The computational complexity of linear optics},
    journal = {Theory of Computing},
    volume  = {9},
    number  = {4},
    pages   = {143--252},
    year    = {2013},
    doi     = {10.4086/toc.2013.v009a004}
}

@article{Grier2022,
    author  = {Grier, Daniel and
               Brod, Daniel J. and
               Arrazola, Juan Miguel and
               Alonso, Marcos Benicio de Andrade and
               Quesada, Nicol{\'a}s},
    title   = {The complexity of bipartite {Gaussian} boson sampling},
    journal = {Quantum},
    volume  = {6},
    pages   = {863},
    year    = {2022},
    doi     = {10.22331/q-2022-11-28-863}
}

@article{Zhong2020,
    author  = {Zhong, Han-Sen and
               Wang, Hui and
               Deng, Yu-Hao and
               Chen, Ming-Cheng and
               Peng, Li-Chao and
               Luo, Yi-Han and
               Qin, Jian and
               Wu, Dian and
               Ding, Xing and
               Hu, Yi and
               Hu, Peng and
               Yang, Xiao-Yan and
               Zhang, Wei-Jun and
               Li, Hao and
               Li, Yuxuan and
               Jiang, Xiao and
               Gan, Lin and
               Yang, Guangwen and
               You, Lixing and
               Wang, Zhen and
               Li, Li and
               Liu, Nai-Le and
               Lu, Chao-Yang and
               Pan, Jian-Wei},
    title   = {Quantum computational advantage using photons},
    journal = {Science},
    volume  = {370},
    number  = {6523},
    pages   = {1460--1463},
    year    = {2020},
    doi     = {10.1126/science.abe8770}
}

@article{Liu2026,
    author  = {Liu, Hua-Liang and
               Su, Hao and
               Deng, Yu-Hao and
               Gong, Si-Qiu and
               Gu, Yi-Chao and
               Tang, Hao-Yang and
               Jia, Meng-Hao and
               Wei, Qian and
               Song, Yu-Kun and
               Wang, Dong-Zhou and
               Zheng, Ming-Yang and
               Chen, Fa-Xi and
               Li, Li-Bo and
               Ren, Si-Yu and
               Zhu, Xue-Zhi and
               Wang, Mei-Hong and
               Chen, Yao-Jian and
               Liu, Yan-Fei and
               Song, Long-Sheng and
               Yang, Peng-Yu and
               Chen, Jun-Shi and
               An, Hong and
               Zhang, Lei and
               Gan, Lin and
               Yang, Guang-wen and
               Xu, Jia-Min and
               He, Yu-Ming and
               Wang, Hui and
               Zhong, Han-Sen and
               Chen, Ming-Cheng and
               Jiang, Xiao and
               Li, Li and
               Liu, Nai-Le and
               Su, Xiao-Long and
               Zhang, Qiang and
               Lu, Chao-Yang and
               Pan, Jian-Wei},
    title   = {{Gaussian} boson sampling with 1,024 squeezed
               states in 8,176 modes},
    journal = {Nature},
    volume  = {653},
    number  = {8115},
    pages   = {687--692},
    year    = {2026},
    doi     = {10.1038/s41586-026-10523-6}
}

@article{Houde2024,
    author  = {Houde, Martin and McCutcheon, Will and
               Quesada, Nicol{\'a}s},
    title   = {Matrix decompositions in quantum optics:
               {Takagi/Autonne}, {Bloch--Messiah/Euler},
               {Iwasawa}, and {Williamson}},
    journal = {Canadian Journal of Physics},
    volume  = {102},
    number  = {10},
    pages   = {497--507},
    year    = {2024},
    doi     = {10.1139/cjp-2024-0070}
}

@article{Arrazola2021,
    author  = {Arrazola, J. M. and Bergholm, V. and Br{\'a}dler, K. and
               Bromley, T. R. and Collins, M. J. and Dhand, I. and
               Fumagalli, A. and Gerrits, T. and Goussev, A. and
               Helt, L. G. and Hundal, J. and Isacsson, T. and
               Israel, R. B. and Izaac, J. and Jahangiri, S. and
               Janik, R. and Killoran, N. and Kumar, S. P. and
               Lavoie, J. and Lita, A. E. and Mahler, D. H. and
               Menotti, M. and Morrison, B. and Nam, S. W. and
               Neuhaus, L. and Qi, H. Y. and Quesada, N. and
               Repingon, A. and Sabapathy, K. K. and Schuld, M. and
               Su, D. and Swinarton, J. and Sz{\'a}va, A. and
               Tan, K. and Tan, P. and Vaidya, V. D. and Vernon, Z. and
               Zabaneh, Z. and Zhang, Y.},
    title   = {Quantum circuits with many photons on a programmable
               nanophotonic chip},
    journal = {Nature},
    volume  = {591},
    pages   = {54--60},
    year    = {2021},
    doi     = {10.1038/s41586-021-03202-1}
}

@article{Maring2024,
    author  = {Maring, Nicolas and Fyrillas, Andreas and Pont, Mathias and
               Ivanov, Edouard and Stepanov, Petr and Margaria, Nico and
               Hease, William and Pishchagin, Anton and
               Lema{\^i}tre, Aristide and Sagnes, Isabelle and
               Au, Thi Huong and Boissier, S{\'e}bastien and
               Bertasi, Eric and Baert, Aur{\'e}lien and Valdivia, Mario and
               Billard, Marie and Acar, Ozan and Brieussel, Alexandre and
               Mezher, Rawad and Wein, Stephen C. and Salavrakos, Alexia and
               Sinnott, Patrick and Fioretto, Dario A. and
               Emeriau, Pierre-Emmanuel and Belabas, Nadia and
               Mansfield, Shane and Senellart, Pascale and
               Senellart, Jean and Somaschi, Niccolo},
    title   = {A versatile single-photon-based quantum computing platform},
    journal = {Nature Photonics},
    volume  = {18},
    pages   = {603--609},
    year    = {2024},
    doi     = {10.1038/s41566-024-01403-4}
}

@article{CorreaAnguita2025,
    author  = {Correa Anguita, Malaquias and Camillini, Anita and
               Marzban, Sara and Robbio, Marco and Seron, Benoit and
               Novo, Leonardo and Renema, Jelmer J.},
    title   = {Experimental validation of boson sampling using detector
               binning},
    journal = {Quantum Science and Technology},
    volume  = {10},
    number  = {3},
    pages   = {035062},
    year    = {2025},
    doi     = {10.1088/2058-9565/adecbc}
}

@misc{Makarovskiy2025,
    author        = {Makarovskiy, Alexander and Slysz, Mateusz and
                     Grodzki, {\L}ukasz and Siera, Dawid and
                     Farnsworth, Thorin and Clements, William R. and
                     Rydlichowski, Piotr and Kurowski, Krzysztof},
    title         = {A Binary Optimisation Algorithm for Near-Term
                     Photonic Quantum Processors},
    year          = {2025},
    eprint        = {2510.08274},
    archivePrefix = {arXiv},
    primaryClass  = {quant-ph}
}

@inproceedings{Bacarreza2026,
    author    = {Bacarreza, Omar and Farnsworth, Thorin and
                 Makarovskiy, Alexander and Wallner, Hugo and
                 Hicks, Tessa and Sempere-Llagostera, Santiago and
                 Price, John J. and Francis-Jones, Robert J. A. and
                 Clements, William R.},
    title     = {Quantum latent distributions in deep generative models},
    booktitle = {Proceedings of the 43rd International Conference
                 on Machine Learning},
    series    = {Proceedings of Machine Learning Research},
    volume    = {306},
    pages     = {4740--4760},
    publisher = {PMLR},
    year      = {2026},
    eprint    = {2508.19857},
    archivePrefix = {arXiv},
    url       = {https://proceedings.mlr.press/v306/bacarreza26a.html}
}

@misc{Park2026,
    author        = {Park, Jessica and Stepney, Susan and
                     D'Amico, Irene},
    title         = {Benchmarking the {ORCA PT-2} Boson Sampler
                     using Minimum Dominating Set Problems},
    year          = {2026},
    eprint        = {2605.30935},
    archivePrefix = {arXiv},
    primaryClass  = {quant-ph}
}

@misc{Karooby2026,
    author        = {Karooby, Elaheh and Hakimi Heris, Masoud and
                     Liu, Yuan and Gu, Qing},
    title         = {Programmable nonlinear function synthesis
                     on a photonic processor with quantum
                     signal processing},
    year          = {2026},
    eprint        = {2609.14153},
    archivePrefix = {arXiv}
}

@online{ORCAPTSeries,
    author  = {{ORCA Computing}},
    title   = {{PT-3} Photonic Quantum Accelerator \& {PT Series}},
    url     = {https://orcacomputing.com/pt-series/},
    year = {2026},
    urldate = {2026-12-21}
}

\end{document}